\documentclass[preprint2,tigten,resetfootnote,letteredappendix,appendixfloats]{aastex7}

\usepackage{hyperref}
\usepackage{romannum}
\usepackage{amsmath}
\usepackage{amsmath}
\usepackage{float}

\shorttitle{First Look at Roman Spectroscopy}
\shortauthors{Sun et al.}

\begin{document}

\pagenumbering{arabic}

\title{Nancy Grace Roman Space Telescope: First Look at the Spectroscopic Data and Early Science Results from Commissioning
}

\author[0000-0001-7957-6202]{Bangzheng Sun} 
\affiliation{IPAC, California Institute of Technology, 1200 E California Blvd, Pasadena, CA 91125, USA}
\email{bzsun@ipac.caltech.edu}

\author[0000-0002-4749-2984]{Yun Wang}
\affiliation{IPAC, California Institute of Technology, 1200 E California Blvd, Pasadena, CA 91125, USA}
\email{wang@ipac.caltech.edu}

\author[0000-0002-2885-8602]{Nikhil Padmanabhan} 
\affiliation{Depts of Physics and Astronomy, Yale University, New Haven, CT 06511, USA}
\email{nikhil.padmanabhan@yale.edu}

\author[0009-0004-6679-009X]{Keith Buckholz} 
\affiliation{Depts of Physics and Astronomy, Yale University, New Haven, CT 06511, USA}
\email{}

\author[0000-0002-6274-1424]{Sebastian von Hausegger}
\affiliation{Depts of Physics and Astronomy, Yale University, New Haven, CT 06511, USA}
\email{}

\author[0000-0002-4462-0709]{Kyle Finner} 
\affiliation{IPAC, California Institute of Technology, 1200 E California Blvd, Pasadena, CA 91125, USA}
\email{kfinner@ipac.caltech.edu}

\author[0000-0001-5294-8002]{Kalina~V.~Nedkova}
\affiliation{IPAC, California Institute of Technology, 1200 E California Blvd, Pasadena, CA 91125, USA}
\email{knedkova@ipac.caltech.edu}

\author[0000-0002-6313-6808]{Gregory L. Walth} 
\affiliation{IPAC, California Institute of Technology, 1200 E California Blvd, Pasadena, CA 91125, USA}
\email{gwalth@ipac.caltech.edu}

\author[0000-0001-7166-6035]{Vihang Mehta} 
\affiliation{IPAC, California Institute of Technology, 1200 E California Blvd, Pasadena, CA 91125, USA}
\email{vmehta@ipac.caltech.edu}

\author[0000-0002-7522-9083]{Ashley J. Ross} 
\affiliation{Department of Physics, The Ohio State University, 191 West 19 Woodruff Avenue, Columbus, OH 43210, USA}
\email{ross.1333@osu.edu}

\author[0000-0003-1665-2073]{Ivelina Momcheva}
\affiliation{ Max-Planck-Institut für Astronomie, Königstuhl 17, D-69117 Heidelberg, Germany}
\email{momcheva@mpia.de}

\author[0000-0002-9136-8876]{Claudia Scarlata}
\affiliation{Minnesota Institute for Astrophysics, School of Physics and Astronomy, University of Minnesota, 316 Church Street SE, Minneapolis, MN 55455, USA}
\email{mscarlat@umn.edu}

\author[0000-0001-6482-3020]{James Colbert}
\affiliation{IPAC, California Institute of Technology, 1200 E California Blvd, Pasadena, CA 91125, USA}
\email{}

\author[0000-0002-3254-9044]{Karl Glazebrook}
\affiliation{JWST Australian Data Centre, Centre for Astrophysics and Supercomputing, Swinburne University of Technology, PO Box 218, Hawthorn, VIC 3122, Australia}
\email{kglazebrook@swin.edu.au}

\author[0000-0002-9256-6735]{Gina Duggan}
\affiliation{IPAC, California Institute of Technology, 1200 E California Blvd, Pasadena, CA 91125, USA}
\email{gduggan@ipac.caltech.edu}

\author[0000-0001-8490-6632]{Thomas S.-Y. Lai}
\affiliation{IPAC, California Institute of Technology, 1200 E California Blvd, Pasadena, CA 91125, USA}
\email{ThomasLai.astro@gmail.com}

\author[0000-0002-0886-8045]{Antonio Addis}
\affiliation{IPAC, California Institute of Technology, 1200 E California Blvd, Pasadena, CA 91125, USA}
\email{}

\author[0000-0002-0086-0524]{Andrew Robertson} 
\affiliation{Observatories, Carnegie Institution for Science, 813 Santa Barbara Street, Pasadena, CA 91101, USA}
\email{arobertson@carnegiescience.edu}

\author[0000-0002-6186-5476]{Shun Saito}
\affiliation{Institute for Multi-messenger Astrophysics and Cosmology, Department of Physics, Missouri University of Science and Technology, 1315 N. Pine St., Rolla MO 65409, USA}
\affiliation{Kavli Institute for the Physics and Mathematics of the Universe (WPI), The University of Tokyo Institutes for Advanced Study (UTIAS), The University of Tokyo, Chiba 277-8583, Japan}
\email{}

\author[0000-0001-7120-2433]{Aimee Schechter}
\affiliation{Minnesota Institute for Astrophysics, School of Physics and Astronomy, University of Minnesota, 316 Church Street SE, Minneapolis, MN 55455, USA}
\email{}

\author[]{Joan Xie}
\affiliation{IPAC, California Institute of Technology, 1200 E California Blvd, Pasadena, CA 91125, USA}
\email{}

\author[0000-0002-9382-9832]{Andreas Faisst}
\affiliation{IPAC, California Institute of Technology, 1200 E California Blvd, Pasadena, CA 91125, USA}
\email{}

\author[0000-0002-1208-119X]{Zachary Slepian} 
\affiliation{Department of Astronomy, University of Florida, 211 Bryant Space Science Center, Gainesville, FL 32611, USA}
\email{}

\author[]{The Roman Galaxy Redshift Survey Project Infrastructure Team}
\affiliation{}
\email{}

\author[]{The Roman Grism-Prism Data Processing System Team}
\affiliation{}
\email{}

\begin{abstract}

We present a first look at slitless spectroscopy with the Wide Field Instrument
grism of the Nancy Grace Roman Space Telescope, using commissioning observations
in the galaxy cluster Abell~3128. 
We have used {\sc Roman Disperser On Sky (RDOS),} our forward-modeling spectroscopic pipeline based on {\sc Roman Disperser}, to process the grism observations. 
Our parent sample consists of 42,244 galaxies with $m_{158}\leq24$ 
over the 0.35~deg$^2$ observed at two position angles. 
Excluding heavily contaminated sources due to the inhomogeneous integration time over the field, 
we obtain redshifts for 1,874 galaxies, $\sim$60\% of which are considered secure
measurements from multiple emission lines; 
the rest are based on a single line identified as H$\alpha$ or [O\,{\sc iii}] from their colors. 
We present the redshift catalog for these galaxies. 
As an illustration of the science enabled by these spectra, we report two protocluster candidates, one at 
$z\approx1.60$ with 15 spectroscopically confirmed members,  
and another at $z\approx 1.33$, possibly with nine members. 
In addition, we measure redshifts from stellar absorption features for galaxies without emission lines out to $z\approx2.3$. The stacked spectra of
55 such galaxies at $z\approx0.4$ and 12 at $z\approx1.9$ show the absorption
bands of cool stars and the Balmer/4000~\AA\ break with the Balmer lines, respectively.
These early results illustrate the power of Roman spectroscopy.
The planned Roman galaxy redshift survey, the High Latitude Wide Area Spectroscopic Survey, will yield unprecedented science returns.

\end{abstract}


\section{Introduction} \label{sec:intro}

The Nancy Grace Roman Space Telescope (Roman;
\citealt{Spergel2015,Akeson2019}; J. Kruk et al., in prep) was launched on August 30, 2026. 
It is a 2.4~m telescope designed for wide-field imaging and spectroscopy in the optical-to-near-infrared wavelength ranges. 
Its Wide Field Instrument (WFI; \citealt{Schlieder2024}, J.~E. Schlieder et al. 2026, in preparation) has 18 detectors with a pixel scale of $0\farcs11$ 
and a field-of-view (FoV) of 0.282~deg$^2$, 
which is $\sim$200 times that of the Wide Field Camera~3 (WFC3) onboard the Hubble Space Telescope (HST). 
In addition to eight imaging filters covering 0.48--2.3~$\mu$m, 
the WFI has two dispersers for slitless spectroscopy. 
The grism covers 1.00--1.93~$\mu$m with a resolving power of $R\sim461\lambda/(1\,\mu$m), 
and the prism covers 0.75--1.80~$\mu$m with $R\sim 80-180$.

With HST, grism surveys with NICMOS \citep[][]{McCarthy1999}, 
the Advanced Camera for Surveys \citep[ACS;][]{Pirzkal2004}, 
and WFC3 \citep[][]{Atek2010,Brammer2012,Treu2015} 
have measured the redshifts and emission lines 
at the level of $\sim10^5$ galaxies \citep[][]{Momcheva2016}. 
With the James Webb Space Telescope (JWST), 
NIRISS and NIRCam Wide Field Slitless Spectroscopy \citep[WFSS; see, e.g.,][]{Willott2022} 
have extended such surveys to longer wavelength ranges \citep[e.g.,][]{Oesch2023,Kashino2023}. 
However, the areas of the HST and JWST surveys are limited at $\ll1$~deg$^2$ by the very small FoVs of the instruments. 

Roman's large FoV will enable it to carry out slitless spectroscopy over very large areas required for cosmological studies. 
The Roman Galaxy Redshift Survey (GRS) is the spectroscopic component of the medium tier of the High Latitude Wide Area Survey (HLWAS), one of the Core Community Surveys. It
will obtain grism spectra over 2,415~deg$^2$ \citep{ROTAC2025}. 
The unknown nature of the observed cosmic acceleration, known as ``dark energy", is a fundamental problem in physics today.
One of the Roman mission objectives is to measure the cosmic expansion history $H(z)$ and growth rate of cosmic large-scale structure $f_g(z)$, in order to differentiate between an unknown energy component and the modification of general relativity as the cause of the observed cosmic acceleration \citep{Guzzo2008,Wang2008}. 
Both of these can be measured by a GRS with sufficient cosmic volume;
$H(z)$ can be measured from baryon acoustic oscillations (BAO) in galaxy clustering \citep{Seo2003,Blake2003}, and $f_g(z)$ from redshift space distortions on large scales \citep{Kaiser1987}. 
The Roman GRS will provide the redshifts
of $\sim10$ million H$\alpha$ emitters at $z=1$--2 and $\sim2$ million [O\,{\sc iii}] emitters at $z=2$--3, to enable powerful dark energy measurements \citep[][]{Wang2022}. 
These spectroscopic data will also enable a wide range of studies of galaxy evolution over large volumes, 
e.g., the progenitors of galaxy clusters \citep[e.g.,][]{Chiang2013,Overzier2016}, 
the quiescent galaxy population \citep[e.g.,][]{Whitaker2013,Fumagalli2016,DEugenio2021}, 
 active galactic nuclei (AGNs) at high redshifts \citep[e.g.,][]{Fan2023,Tee2023,Matthee2024} 
 as well as changing-look AGNs \citep[e.g.,][]{Lopez-Navas2022,Ricci2023}, 
and many more. 

In this paper, we present a first look at the grism data from Roman commissioning, 
based on observations of the galaxy cluster Abell~3128 taken during the commissioning phase. 
We have chosen this field due to its deep imaging (in 5 filters) and spectroscopy (with two grism position angles) carried out as part of the Roman First Images\footnote{\href{https://www.nasa.gov/romanfirstimages/}{https://www.nasa.gov/romanfirstimages/}} campaign. 
We have measured emission lines and present the redshift catalog 
and example spectra of Emission Line Galaxies (ELGs) and absorption-line galaxies (ALGs). 
As examples of science enabled by these spectra, 
we report two protocluster candidates at $z\approx 1.60$ and $z\approx 1.33$, and present spectral analysis of ALGs. 

This paper is structured as follows.
We present the data in \S\ref{sec:data}, and our redshift measurement in \S\ref{sec:redshift}.
We give example spectra in \S\ref{sec:showcase}, and discuss examples of early Roman science in \S\ref{sec:science}. We discuss implications of our results in \S\ref{sec:sci_future}, and summarize in \S\ref{sec:summary}.
All magnitudes used in this work are in the AB system. 
We adopted a flat $\Lambda$CDM cosmology 
with $H_0=70.0$~km~s$^{-1}$~Mpc$^{-1}$, $\Omega_m=0.30$, 
and $\Omega_\Lambda=0.70$ throughout the work.

\section{Data} \label{sec:data}

\subsection{Roman WFI Observations of Abell~3128} \label{sec:obs}

The galaxy cluster Abell~3128 ($z=0.059$) was observed with the Wide Field Instrument during the commissioning phase of Roman 
under program 1061. 
The field also contains the background cluster ACT-CL~J0330$-$5227 at $z=0.44$ \citep[][]{Werner2007,Hincks2010,Finner2026}. 
The observations consist of direct imaging in five filters (F062, F106, F146, F158, and F213) 
and slitless spectroscopy with the grism at two different position angles, all centered on the same pointing 
of R.A.~$=52\fdg6792$, Decl.~$=-52\fdg5306$. 
We note that we do not include F146 in our analysis because the photometric information contained 
in this very wide band (0.93--2.00~$\mu$m) is redundant given that both F106 and F158 are available. 

\begin{figure}
    \centering
    \includegraphics[width=0.95\linewidth]{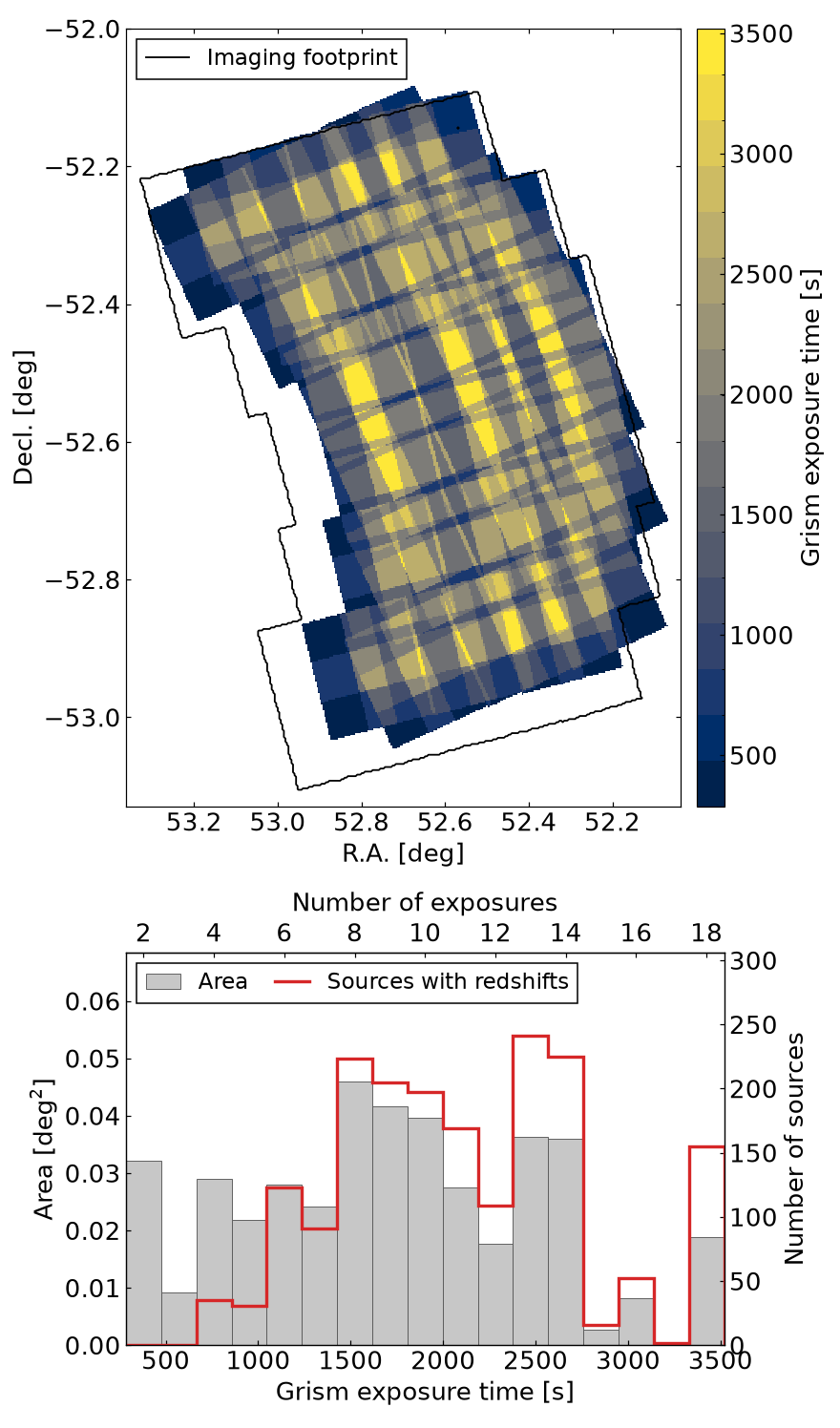}
    \caption{
    Top: WFI grism exposure map of the Abell~3128 field. 
    The black polygon shows the WFI imaging footprint. 
    {\it Bottom: }
    Histogram of the exposure time and the corresponding number of frames across the field. 
    The red histogram shows the exposure times of the 1,874 galaxies with redshifts
    (right axis). 
    It starts at 761~s (four exposures), because regions with
    shorter exposure times are almost entirely covered by only one pass, and we required spectra from both passes for a redshift measurement (\S\ref{sec:grism-data}).
    }
    \label{fig:expmap}
\end{figure}

The grism observations were obtained in two passes. 
The first pass was taken on October 26, 2026, together with the imaging, 
and the second on November 8, 2026. 
Each pass consists of nine exposures of 190~s with multi-accumulation table {\tt SP\_190\_12} 
distributed over four dither positions separated by up to $\sim4'$ 
so that the gaps between the 18 detectors are filled. 
The aperture position angles of the two passes differ by $10\arcdeg$ 
at $\sim105\arcdeg$ and $115\arcdeg$, respectively. 
In total, there are 18 grism exposures (324 detector frames). 
Because of the dithers and the detector gaps, 
the number of exposures that cover a given source ranges from 2 to 18, 
with a median of 9, which corresponds to a total exposure time of $\sim380$--3,424~s 
with a median of $\sim1,712$~s. 
For the sources with a measured redshift, the median is 11 exposures or $\sim2,092$~s. 
Figure~\ref{fig:expmap} shows the exposure map of the grism observations in this field (top panel) 
and the histogram of the exposure time and number of exposures (bottom panel). 

\subsection{Imaging and source catalog} \label{sec:imaging}

The detailed reduction procedures of the WFI images and the photometry are described in \citet[][]{Finner2026}. 
Briefly, we started from the Level~2 count-rate images retrieved from the Mikulski Archive for Space Telescopes (MAST), 
which were processed with {\sc romancal}~1.2.0 under the calibration context {\tt roman\_0104.pmap}. 
Each exposure was corrected for a repeatable large-scale background pattern, 
registered to Gaia~DR3, 
and drizzled onto a common grid of $0\farcs055$ per pixel. 
The mosaics cover 0.487~deg$^2$, 
and the median exposure times and $5\sigma$ point-source depths are listed in Table~\ref{tab:imaging}. 

\begin{table}
\centering
\caption{Roman WFI imaging of Abell~3128. Exposure times and depths are
medians over the footprint. Depths are measured for point sources in an aperture of
$r=0\farcs2$. The FWHM and half-light radius $r_{50}$ are those of the
empirical point spread functions. 
}
\label{tab:imaging}
\begin{tabular}{lcccc}
\hline\hline
Filter & Exposure & $5\sigma$ depth & FWHM & $r_{50}$ \\
 & (s) & (mag) & & \\
\hline
F062 & 4,491 & 28.28 & $0\farcs150$ & $0\farcs108$ \\
F106 & 1,929 & 27.43 & $0\farcs154$ & $0\farcs125$ \\
F146 & 1,518 & 27.85 & $0\farcs164$ & $0\farcs142$ \\
F158 & 1,929 & 27.29 & $0\farcs170$ & $0\farcs149$ \\
F213 & 1,929 & 25.85 & $0\farcs201$ & $0\farcs205$ \\
\hline
\end{tabular}
\end{table}

Sources were detected and extracted from the F158 mosaic with {\sc SExtractor} \citep{Bertin1996}. 
Their fluxes in the other filters were measured in dual-image mode, 
with the F158 mosaic as the detection image. 
We used {\tt DEBLEND\_NTHRESH} of 32 with a minimum contrast of 0.005.
We required the {\tt ISOAREA} to be at least five pixels, 
and the catalog contains 390,126 sources with S/N$~\geq5$ in F158. 
Throughout this work we denote $m_{158}$ as the kron-like magnitude ({\tt MAG\_AUTO}) in F158. 
We also use three other quantities measured on the F158 image: 
the half-light radius $r_{50}$ ({\tt FLUX\_RADIUS} when {\tt PHOT\_FLUXFRAC} is set to 0.5), 
the stellarity index ({\tt CLASS\_STAR}), 
and the extraction flags. 

The photometry catalog is used for two purposes in this work. 
First, it defines the sample: we extract spectra for the 70,323 sources with $m_{158}\leq24$. 
Second, they provide the positions and light profiles (distributions) 
from which the spectral traces of all sources, including contaminating neighbors are predicted. 
The half-light radius is used in addition to correct the extracted fluxes for the light falling outside the extraction aperture. 

We note that the sample is not affected by spurious detections: 
among the galaxies with grism coverage at both position angles, 
99.9\% of them have $\geq 5\sigma$ detections in at least two other bands, 
and the median F158 signal-to-noise ratio is 63 even at $23.5<m_{158}\leq24$. 

\begin{deluxetable*}{crccccrcc}
\tablecaption{Galaxy number counts in the Abell~3128 field (0.487 deg$^2$)}. 
\label{tab:counts}
\tablehead{\colhead{$m_{158}$} & \colhead{$n$} & \colhead{$N(m)$} & \colhead{$N(<m)$} & \colhead{} & \colhead{$m_{158}$} & \colhead{$n$} & \colhead{$N(m)$} & \colhead{$N(<m)$} \\
\colhead{(mag)} & \colhead{} & \colhead{(mag$^{-1}$ deg$^{-2}$)} & \colhead{(deg$^{-2}$)} & \colhead{} & \colhead{(mag)} & \colhead{} & \colhead{(mag$^{-1}$ deg$^{-2}$)} & \colhead{(deg$^{-2}$)}}
\startdata
17.00--17.25 & 58 & $476$ & $1{,}095$ & & 20.50--20.75 & 1{,}250 & $10{,}269$ & $15{,}009$ \\
17.25--17.50 & 72 & $591$ & $1{,}243$ & & 20.75--21.00 & 1{,}504 & $12{,}356$ & $18{,}098$ \\
17.50--17.75 & 102 & $838$ & $1{,}452$ & & 21.00--21.25 & 1{,}715 & $14{,}089$ & $21{,}620$ \\
17.75--18.00 & 123 & $1{,}010$ & $1{,}705$ & & 21.25--21.50 & 2{,}096 & $17{,}219$ & $25{,}925$ \\
18.00--18.25 & 148 & $1{,}216$ & $2{,}009$ & & 21.50--21.75 & 2{,}324 & $19{,}092$ & $30{,}698$ \\
18.25--18.50 & 199 & $1{,}635$ & $2{,}417$ & & 21.75--22.00 & 2{,}820 & $23{,}167$ & $36{,}490$ \\
18.50--18.75 & 253 & $2{,}078$ & $2{,}937$ & & 22.00--22.25 & 3{,}200 & $26{,}289$ & $43{,}062$ \\
18.75--19.00 & 348 & $2{,}859$ & $3{,}652$ & & 22.25--22.50 & 3{,}794 & $31{,}169$ & $50{,}854$ \\
19.00--19.25 & 387 & $3{,}179$ & $4{,}446$ & & 22.50--22.75 & 4{,}450 & $36{,}558$ & $59{,}994$ \\
19.25--19.50 & 533 & $4{,}379$ & $5{,}541$ & & 22.75--23.00 & 5{,}261 & $43{,}220$ & $70{,}799$ \\
19.50--19.75 & 632 & $5{,}192$ & $6{,}839$ & & 23.00--23.25 & 5{,}981 & $49{,}135$ & $83{,}083$ \\
19.75--20.00 & 761 & $6{,}252$ & $8{,}402$ & & 23.25--23.50 & 6{,}911 & $56{,}776$ & $97{,}277$ \\
20.00--20.25 & 884 & $7{,}262$ & $10{,}218$ & & 23.50--23.75 & 8{,}151 & $66{,}962$ & $114{,}017$ \\
20.25--20.50 & 1{,}083 & $8{,}897$ & $12{,}442$ & & 23.75--24.00 & 9{,}420 & $77{,}388$ & $133{,}364$
\enddata
\tablecomments{Magnitudes are measured in the F158 filter. 
For each bin we list the number of galaxies $n$, the
differential counts $N(m)$, and the cumulative counts $N(<m)$, which include the galaxies brighter than $m_{158}=17$. 
Stars (\texttt{CLASS\_STAR}~$>0.8$) are removed. %The area is 0.487~deg$^2$. 
The counts include the members of the galaxy clusters in this field.}
\end{deluxetable*}

\subsection{Grism Data Reduction} \label{sec:grism-data} 

The WFI grism covers $1.00$--1.93$\mu$m with a dispersion of $\sim11$~\AA~pixel$^{-1}$ 
and a nominal resolving power of $R\sim475$--900. 
We started from the Level~2 count-rate frames of the 18 detectors (324 frames in total). 
The geometry of the spectra is described by the WFI grism optical model\footnote{Adopted from \href{https://github.com/RomanSpaceTelescope/GDPS_optical_model}{https://github.com/\\RomanSpaceTelescope/GDPS\_optical\_model}. }: 
for a source at a given sky coordinate, it gives the location of the trace of each spectral order 
and the wavelength along it on each detector. 
We reduced the data 
using our own forward modeling tool, {\sc RDOS (Roman Disperser On Sky)},
with its Roman WFI grism reduction pipeline based on the {\sc Roman Disperser} (N. Padmanabhan et al., in preparation). 
The steps are detailed as follows. 

\noindent $\bullet$ {\bf Alignment.} 
We use the latest optical model 
publicly released by the Roman Grism-prism Data Processing System (GDPS) team, and find that 
the predicted first-order traces 
are offset from the observed ones by about one pixel. 
Therefore, we refined the pointing of every detector frame with isolated stars 
at $15.5<m_{158}<19.5$. 
For each star, we measured the offset across the dispersion from the center of the trace, 
and the offset along the dispersion from the position of the sharp blue cut-off 
on the bandpass. 
We then fitted these measurements and found 
that the median offset is $0\farcs10$; 
the rotation is off by at most $0\fdg012$ in position angle. 
After the correction, the residual scatter of the star traces across the dispersion is $\sim0.14$~pixel. 

\noindent $\bullet$ {\bf Source cutouts.} 
For each source we used all detector frames 
that contain its entire first-order trace. 
The frame was resampled along the predicted trace by 
linearly interpolating it onto a common grid of 846 wavelength pixels of 11~\AA\ each, 
and 31 pixels of $0\farcs11$ across the dispersion direction ($\pm1\farcs65$) from the trace. 

\noindent $\bullet$ {\bf Decontamination. } 
In slitless spectroscopy, the spectra of neighboring sources overlap. 
Contamination from neighbors is the main systematic effect in our spectra: 
for about half of the galaxies in the parent sample defined below, 
the continua of other sources that is predicted inside the extraction aperture 
exceeds the continuum of the galaxy itself. 
We applied decontamination following the procedure below. 

For each cutout we selected the catalog sources with a spectral trace on the same detector frame 
that passes within 27~pixels of the trace of the target. 
We included first order of sources with $m_{158}<24.5$, 
zeroth order of sources with $m_{158}<22$, 
and the second order of sources with $m_{158}<17.5$. 

Each source was assigned a flat $f_\lambda$ spectrum normalized to its F158 flux, 
which we converted to count rates with the sensitivity curve 
and a light profile from the segmentation map from its F158 image. 
Then, the summed model was scaled to the data on a per-cutout basis 
and fitted on the pixels that are more than 3 pixels away from the trace of the target, 
and subtracted. 
We note that the subtraction is approximate because the true spectra of the neighbors are not flat.

The model does not include emission lines of the neighbors:  we did not assign such lines to individual neighbors or remove them from the spectra.
Instead, a candidate line is confirmed only if it is detected for both grism position angles and passes the tests of \S\ref{sec:vetting}.

\noindent $\bullet$ {\bf Background subtraction. } 
The local background was estimated and subtracted locally. 
We used the median of the pixels $\geq0\farcs66$ (6~pixels) away 
from the trace. 
Pixels with the predicted contamination are excluded. 

\noindent $\bullet$ {\bf Stacking and extraction. } 
The cleaned cutouts of a source were combined with median stacking. 
We made three stacks per source: 
one with all exposures, and one for each of the two passes. 
Because the position angles of the two passes differ by $10\arcdeg$, 
the spectrum of a neighbor or a zeroth-order image falls at a different position relative to the target 
in the two passes. 
Therefore, a real emission line of the target must instead appear at the same wavelength in both passes. 
We then extracted the 1D spectra by summing the stacked 2D spectrum over five pixels ($0\farcs55$) centered on the trace. 

The area over which the grism spectra are obtained is 0.42~deg$^2$, 
which includes 0.35~deg$^2$ with exposures from both position angles. 
The median 5$\sigma$ line flux limit of the grism data is $\sim9\times10^{-17}$~erg~s$^{-1}$~cm$^{-2}$. 

Of the 70,323 sources with $m_{158}\leq24$, 57,755 have their first-order spectrum 
in at least two grism exposures. 
45,330 of them have spectra in both passes, 
so that the two can be compared. 
After removing the 3,086 possible stars ($\rm CLASS\_STAR>0.8$ from {\sc SExtractor}), 
42,244 galaxies remain, 
which is the parent sample of this work.

\section{Redshift measurement} \label{sec:redshift}

We measured redshifts from emission lines following the steps described in the subsections below. 

\subsection{Line search} \label{sec:linesearch}

For the spectrum of each source, 
we subtracted the continuum from the 1D spectrum 
and filtered the residual with a Gaussian profile 
weighted by the inverse variance. 
A line candidate is identified as a peak with a signal-to-noise ratio S/N~$\geq5$ between 1.02 and 1.90$\mu$m in the stacked spectrum. 
We further required S/N~$\geq2.5$ at the same wavelength in the stack of each of the two passes. 
As a result, 5,747 galaxies of the 42,244 have at least one line candidate. 

\subsection{Tests on the candidate lines} \label{sec:vetting}

A peak in a slitless spectrum is not necessarily an emission line from the target. 
It can be a zeroth order image, an emission line, a detector artifact, 
or the sharp continuum edge of a neighbor. 
Therefore, we measured the shape of each candidate in the 2D stack and in individual exposures, 
and kept only those that satisfy all of the following conditions:
\begin{enumerate}

\item The line is centered on the trace: its centroid across the dispersion 
is within one pixel of the predicted trace, 
and the centroids measured in the two passes agree within 1.5~pixels.

\item The line is present in individual exposures: 
its flux can be measured in at least four exposures and is positive in at least 80\% of them, 
and no single exposure exceeds $4\times$ the median. 

\item The line is ``compact'' 
so that it is not the overlapping spectrum of a neighbor: 
its width in the cross-dispersion direction is at most 3.2~pixels, 
and at least half of its flux within $\pm6$~pixels of the trace falls inside the extraction aperture. 

\item The line has a plausible width: a Gaussian fit gives FWHM between 15 and 150~\AA. 

\item The spectrum around the line is clean: there is no negative feature below $-7\sigma$ within 500~\AA\ of the line, 
which would indicate failed continuum modeling or an over-subtracted neighbor contaminant. 

\item The predicted continuum inside the aperture at the position of the line is smaller than the line flux. 
\end{enumerate}

In the parent sample, 2,623 galaxies have a line that passes these tests. We refer to these as verified lines. 

3,124 of the 5,747 sources failed at least one test. 
The position across the dispersion is the most important test: 
58\% of the rejected candidates are not centered on the trace. 
In addition, 36\% of the rejected candidates failed the individual-exposure test, 26\% the compactness test, 23\% the predicted contamination test, 16\% the line-width test, and 8\% the negative-feature test.
This indicates that the main
contaminant is light from neighboring sources that falls close to the trace of the object, 
so that observations at more position angles and 
a better contamination model are the most important to improve the sample. 

\subsection{Line identification} \label{sec:lineid}

We identified the lines by cross-correlating the S/N spectrum 
with a template of emission lines following Sun et al. (2026, in preparation). 
The template contains [O\,{\sc ii}]\,$\lambda3727$, H$\gamma$,
H$\beta$, [O\,{\sc iii}]\,$\lambda\lambda4959,5007$, H$\alpha$, [N~{\sc ii}]$\lambda\lambda6548,6583$,
[S\,{\sc ii}]\,$\lambda6725$, [S\,{\sc iii}]\,$\lambda\lambda9068,9531$,
He\,{\sc i}\,$\lambda10830$, Pa$\gamma$, Pa$\beta$, Pa$\alpha$, and
[Fe\,{\sc ii}]\,$\lambda\lambda12570,16440$, with weights between 0.3 and 1
that follow their typical relative strengths. For each trial redshift between
0 and 3.2, in steps of 0.0005, the score is the weighted sum of the S/N at
the expected wavelengths of the lines that fall in the spectrum, normalized
by the root sum of squares of the weights. 

\textit{Multiple lines.} A redshift is based on multiple lines when at least 
two lines are detected at $\geq3\sigma$ and more than 45~\AA\ apart at the 
best redshift, and the score is at least 6. We rejected the solution if 
another redshift with two or more lines reaches 85\% of the best score. We 
also rejected it if more than three peaks above $4\sigma$, each at least half 
as strong as the strongest identified line, are left without identification. 
When two solutions have similar scores and one of them contains a doublet 
with the expected flux ratio ([O\,{\sc iii}]\,$\lambda\lambda4959,5007$ or 
[S\,{\sc iii}]\,$\lambda\lambda9068,9531$), we adopted that solution. 

\begin{figure}
    \centering
    \includegraphics[width=0.99\linewidth]{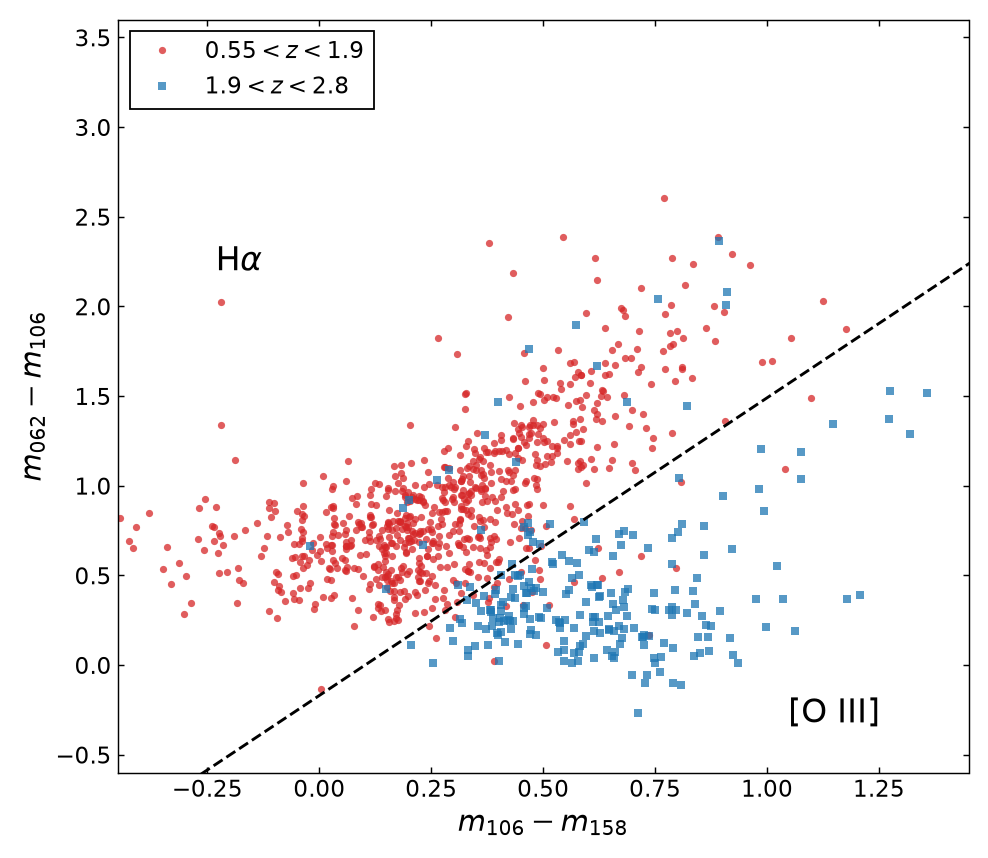}
    \caption{
The color distribution of sources with multi-line redshifts.
The red points are H$\alpha$ emitters at $0.55<z<1.9$, 
and the blue squares are [OIII] emitters at $1.9<z<2.8$. 
    The black dashed line is given by Eq.~(\ref{eq:ha-oiii-cut}). }
    \label{fig:ha-oiii-cut}
\end{figure}

\textit{Single line.} When only one line is detected, we required
${\rm S/N}\geq5$, a score above 5, and a FWHM below 150~\AA. 
A single line is assumed to be H$\alpha$ at $0.55<z<1.9$ or [O\,{\sc iii}]\,$\lambda5007$ at $1.0<z<2.8$. 
We separated the two cases with the broad-band colors: the line is taken as
[O\,{\sc iii}] if
\begin{equation} \label{eq:ha-oiii-cut}
(m_{062}-m_{106}) - 1.66\,(m_{106}-m_{158}) \leq -0.17 ,
\end{equation}
and as H$\alpha$ otherwise. 
We derived this boundary empirically from the 1,007 sources with multi-line redshifts. 
We first divided them into two groups:  
(1) sources at $0.55<z<1.9$ where H$\alpha$ 
is in the grism bandpass and 
(2) Sources at $1.9<z<2.8$ 
where [O~{\sc iii}] is in the grism bandpass but H$\alpha$ is not. 
As shown in Figure~\ref{fig:ha-oiii-cut}, 
the two groups of objects can be clearly separated by the black dashed line (Eq.~\ref{eq:ha-oiii-cut}). 
This is because the Balmer break falls within the F106 filter at $1.5\lesssim z\lesssim 2.2$. 
Of the 769 sources in the first group, 739 (96\%) fall on the H$\alpha$ side of the boundary, 
and of the 238 sources in the second group, 206 (87\%) fall on the [O~{\sc iii}] side. 

We considered only H$\alpha$ and [O~{\sc iii}] for single-line objects 
because the four bands (F062, F106, F158, F213) available in this field 
are not sufficient to separate other identifications such as [S~{\sc iii}]$\lambda9531$ and [O~{\sc ii}]$\lambda3727$. 
This would be possible with the full set of WFI filters: 
each identification of a single line places the galaxy at a different redshift, 
and therefore places the Balmer/4000~\AA\ break at a different observed wavelength.
For example, a line observed at 1.5~$\mu$m is at $z\sim0.6$, 1.3, 2.0, or 3.0 
if it is [S~{\sc iii}]$\lambda9531$, H$\alpha$, [O~{\sc iii}]$\lambda5007$, or [O~{\sc ii}]$\lambda3727$, and the 
break is then at $\sim$0.63, 0.91, 1.20, or 1.61~$\mu$m, which falls in F062, F087, F129, or F158, respectively.
The bands on the blue side of the break are
fainter than those on the red side, so the filter in which the flux drops
shows which identification is correct. 
Two of these four filters needed for this purpose, F087 and F129, were not used in this field in the commissioning observations.

In both the multi-line and single-line cases, 
we finally required that the verified line of the source
(\S\ref{sec:vetting}) coincides, within 45~\AA, with one of the lines
of the adopted solution. This requirement is essential. When we applied the
cross-correlation to spectra with inverted sign, which contain no real
emission lines, it returned a multi-line solution as often as for the real
spectra. The cross-correlation alone is therefore not reliable for these
data, and the reliability of our redshifts rests on the verified line. 

\subsection{Redshift sample} \label{sec:zsample}

We obtained redshifts for 1,874 of the 42,244 galaxies in the parent sample (4.4\%). 
Of these, 1,090 are based on multiple lines (465 on three or more),
and 784 on a single line (686 assumed to be H$\alpha$ and 98 [O~{\sc iii}]$\lambda5007$ based on color selection, see Figure~\ref{fig:ha-oiii-cut}).
The redshifts range from 0.02 to 3.16 with a median of 1.28.

\begin{figure}
    \centering
    \includegraphics[width=0.99\linewidth]{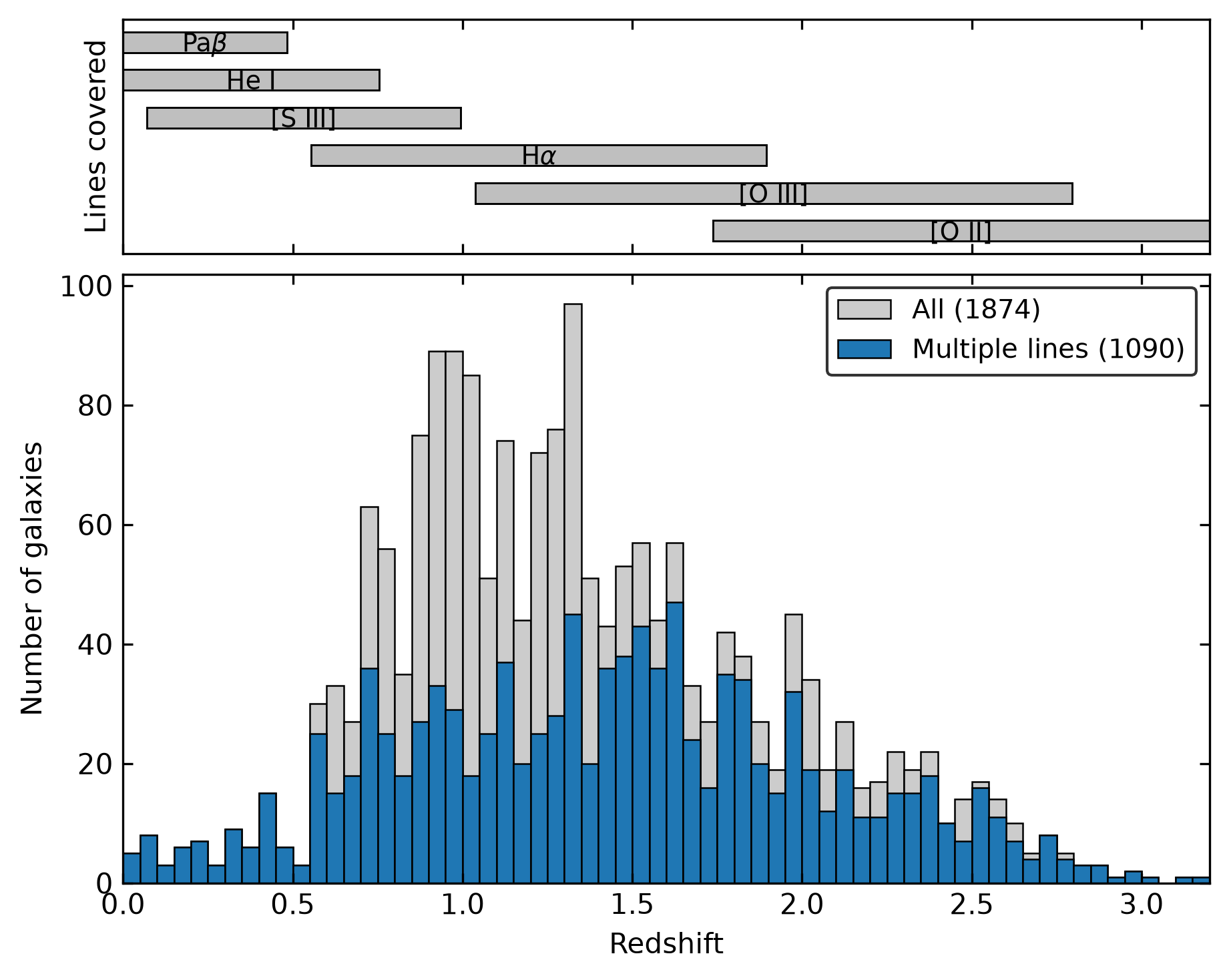} \\
    \includegraphics[width=0.99\linewidth]{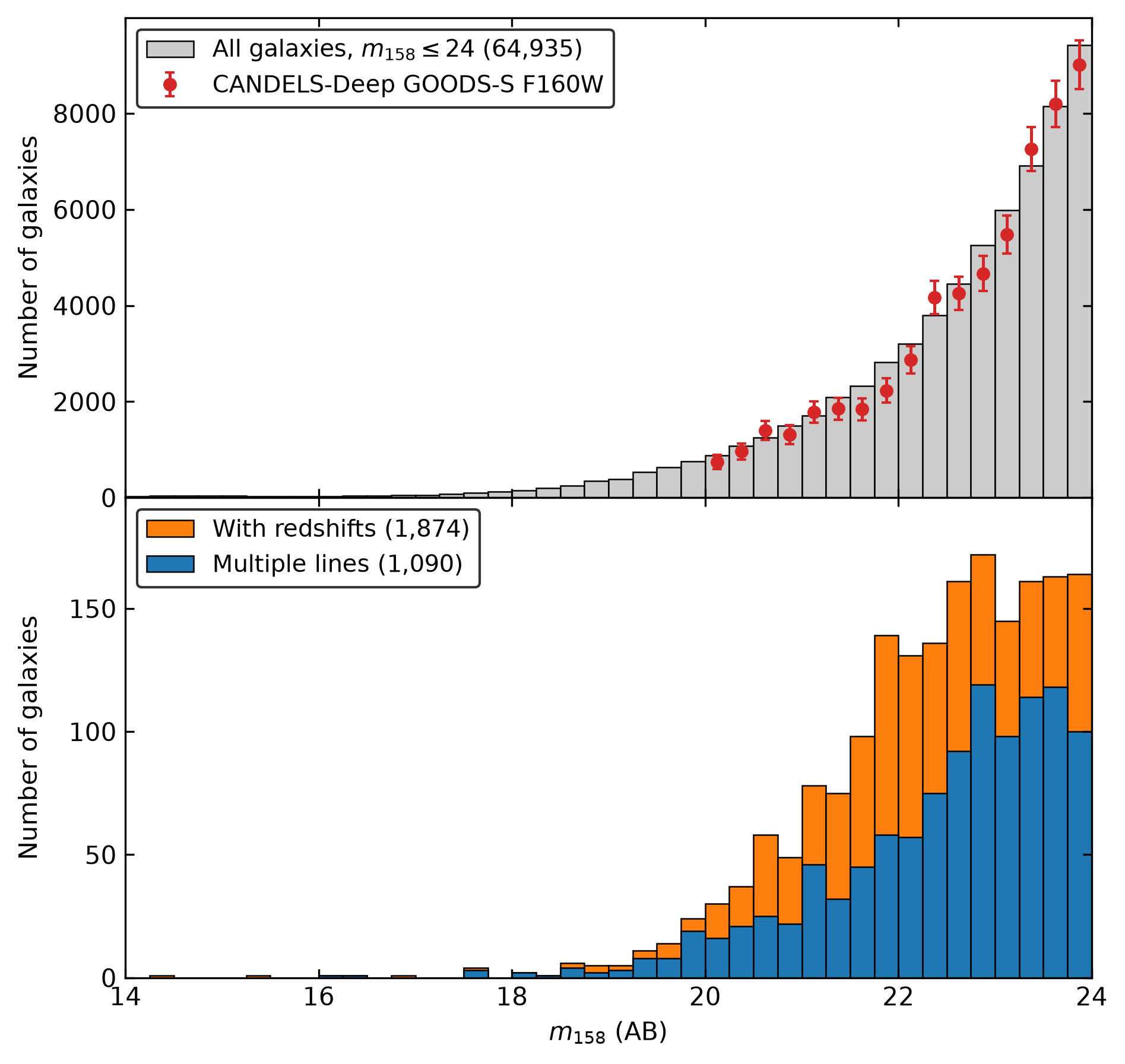}
    \caption{
    {\it Top}: 
    Redshift distribution of the 1,874 galaxies in the parent sample with a measured redshift. 
    The histogram has a bin size of $\Delta z=0.05$. 
    The histograms show the redshifts of all sources (gray) and based on multiple emission lines (blue). 
    The gray bars in the upper panel show the redshift range over which 
    each major emission line falls within $1.02$--1.90$\mu$m, 
    which is the wavelength range of our line search. 
    The red points show the F160W counts in the CANDELS-Deep region of
    GOODS-S \citep[][]{Guo2013}, scaled to the area of our field (0.487~deg$^2$);
    {\it Bottom}: 
    The gray histogram shows all 64,935 galaxies with $m_{158}\leq24$ in the imaging catalog (after removing 5,388 point-like sources, which are likely stars). 
    The orange histogram shows $m_{158}$ distribution of the 1,874 galaxies in the parent sample with a measured redshift, in bins of 0.25~mag; 
    the blue histogram shows those based on multiple emission lines. 
    }
    \label{fig:z-dist}
\end{figure}

Figure~\ref{fig:z-dist} shows the redshift distribution of the sample. 
Its shape is largely dependent on which emission lines fall in the grism bandpass. 
Only 71 galaxies have $z<0.55$, where H$\alpha$ is blueward to the wavelength coverage 
and the redshifts rely on weaker lines ([S~{\sc iii}]), He~I, 
and the Paschen series lines. 
Most of the sample (1,467 galaxies, or 78\%) lies at $0.55<z<1.90$, 
where H$\alpha$ falls in the bandpass. 
The fraction of single-line redshifts is highest at
$0.55<z<1.03$ (58\%), 
where H$\alpha$ is the only strong line in the bandpass. 
It drops to 41\% at $1.03<z<1.90$, where both H$\alpha$ and
[O\,{\sc iii}] are within the bandpass.
The remaining 336 galaxies are at $z>1.90$, 
where the redshifts rely mainly on [O~{\sc iii}] 
together with the weaker [O~{\sc ii}]$\lambda3727$ or H$\beta$ when they are detected. 
We note that the distribution is not corrected for incompleteness 
or for the variation of the 
sensitivity with wavelength and FoV position, 
and thus does not represent the intrinsic redshift distribution of the galaxies. 

A measurement of the purity of the sample requires an independent spectroscopic sample, 
which is not available for this field. 
However, we tested how often our measurement in this section 
selects a line that is not real 
by combining the first-pass exposures of one galaxy with the second-pass exposures 
of another galaxy of similar $m_{158}$, 
and by repeating the analysis $1\arcsec$ off the trace. 
The lines accepted in these tests correspond to $\sim2$--3\% of the multi-line redshifts and 5--9\% of the single-line redshifts. 
Adding the wrong identifications expected for the single lines (see \S\ref{sec:lineid}), 
this suggests that about 97\% of the multi-line redshifts 
and 80--85\% of the single-line redshifts are correct, 
or about 90\% of the entire sample. 
We note that these values are only estimates which are likely conservative,
and do not represent the actual redshift purity of the sample, 
which remains to be measured with independent spectroscopy.

\section{Example spectra} \label{sec:showcase}

In this section, we show examples of the extracted spectra for individual galaxies. 
We first show ten emission-line galaxies 
and then three galaxies without emission lines 
whose redshifts can be measured from stellar absorption features. 

\subsection{Emission-line galaxies (ELGs)} \label{sec:showcase_em}

\begin{figure*}
    \centering
    \includegraphics[width=0.85\linewidth]{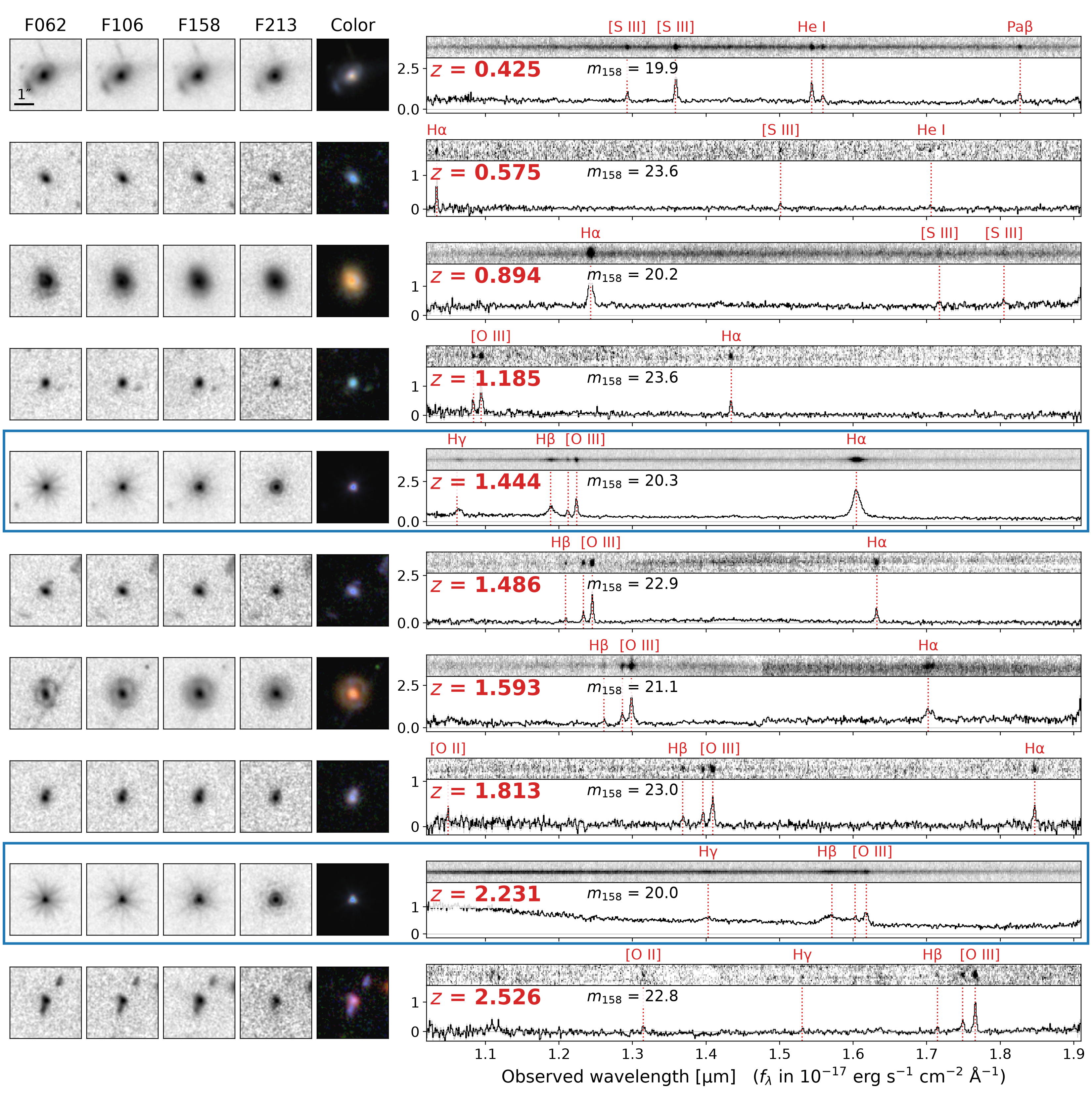}
    \caption{
    Roman WFI grism spectra of 10 sources in Abell~3128,
    ordered by redshift.
    For each source, we show the F062, F106, F158, and F213
    images, the color composite ($4\arcsec \times 4\arcsec$),
    the stacked 2D spectrum, and the extracted 1D spectrum.
    The gray shaded region represents the $1\sigma$ uncertainty.
    Dotted red lines mark the expected positions of emission lines.
    The two sources framed in blue are quasars and are unresolved. 
    They are not part of the parent sample of
    galaxies, but are included in the redshift catalog in Appendix~\ref{sec:z_cat}. 
    }
    \label{fig:showcase_emlines}
\end{figure*}

Figure~\ref{fig:showcase_emlines} shows the spectra of 10 sources with redshifts based on multiple emission lines. 
We selected them to cover a wide range of redshift of $z=0.43$--2.53 and brightness of $m_{158}=19.9$--23.6. 
Each source was observed in 8--18 exposures, or 1.5--3.4~ks. 

The set of lines changes with redshift as described in \S\ref{sec:zsample}. 
At $z=0.425$, we detect [S~{\sc iii}]$\lambda\lambda9068,9531$, He~I$\lambda10830$, Pa$\gamma$, and Pa$\beta$ in a single spectrum. 
At $z=0.575$ and $z=0.894$, H$\alpha$ is detected together with [S~{\sc iii}]. 
At $z=1.185$--1.813, both H$\alpha$ and [O~{\sc iii}] are detected, 
and H$\beta$ is also detected in all but the faintest sources. 
At $z=2.231$--2.526, H$\alpha$ is beyond the red end of the spectrum, and the redshifts rely on [O~{\sc iii}] and H$\beta$. 
The [O~{\sc iii}] doublet is separated in all seven sources at $z>1$, whereas H$\alpha$ and the [N~{\sc ii}] doublet are blended. 

The two sources framed in blue in Figure~\ref{fig:showcase_emlines}, at
$z=1.444$ and 2.231, are quasars. 
The first has $M(2540\AA)=-23.4$ and its spectrum shows broad H$\alpha$, H$\beta$ and H$\gamma$ together with narrow [O~{\sc iii}], 
and its H$\alpha$ has an observed FWHM of about 2,400~km~s$^{-1}$. 
The second has $M(1920\AA)=-24.5$; its spectrum shows a blue continuum and broad H$\beta$ with an observed FWHM of about 3,400~km~s$^{-1}$. 
Both of them have {\tt CLASS\_STAR~$>0.8$}, and thus are not in the parent sample and are not counted among the redshifts of
\S\ref{sec:zsample}, but they are included in the redshift catalog
(Appendix~\ref{sec:z_cat}). 

These also include an example of residual contamination. 
The continuum of the source at $z=1.593$ rises abruptly at $\lambda_{\rm obs}=1.48\mu$m. 
The 2D spectrum shows that this step is due to a neighboring spectrum that overlaps the trace of the source 
and was not fully removed by our contamination model. 
The emission lines are not affected, 
since they are compact and centered on the trace.

\subsection{Absorption-line galaxies (ALGs)} \label{sec:showcase_abs}

\begin{figure*}
    \centering
    \includegraphics[width=0.85\linewidth]{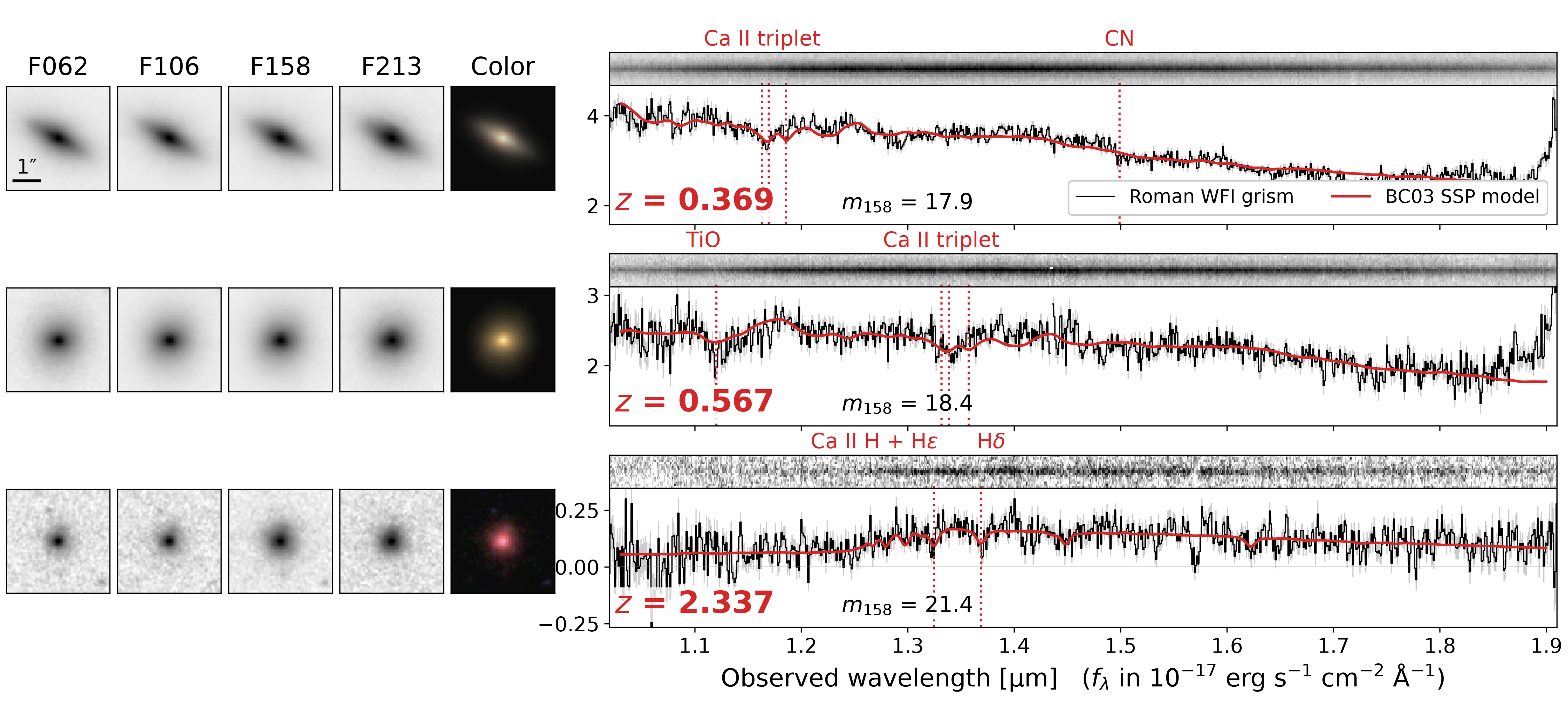}
    \caption{Roman WFI grism spectra of three galaxies without emission lines,
    with redshifts measured from stellar absorption features. 
    The layout follows Figure~\ref{fig:showcase_emlines}. The red curve is the best combination of \citet[][]{Bruzual2003} SSP models at the redshift given in each panel. 
    Dotted red lines mark the absorption features.
    }
    \label{fig:absorption}
\end{figure*}

Many bright galaxies in the field show no emission lines, 
and therefore, they are not in the redshift sample of \S\ref{sec:zsample}. 
Their continuum, however, is detected at sufficiently high S/N, 
and thus their redshifts can be determined from stellar absorption features. 
Figure~\ref{fig:absorption} shows three such examples, 
and we discuss the scientific meaning of such spectra in \S\ref{sec:alg}.

We measured the redshifts by fitting the 1D spectrum between 1.03 and 1.90$\mu$m with simple stellar population models of \citet[][]{Bruzual2003} at $0<z<3.2$. 
We allowed the age to vary between 0.01--15~Gyr 
and fixed the metallicity at solar metallicity. 
As discussed in \S\ref{sec:showcase_em}, 
residual contamination can produce a sudden increase of flux 
in the continuum that resembles a spectral break. 
Since neighboring spectra overlap differently in the two passes, 
such an increase generally appears only in one of them. 
Therefore, we visually examined the spectra from the two passes 
and required that they are consistent with each other. 

The three objects are briefly discussed below. 

\noindent $\bullet$ {\it $z=0.369$.} 
This galaxy has $m_{158}=17.9$. 
The Ca\,{\sc ii} triplet
($\lambda\lambda8498,8542,8662$) is detected at 1.16--1.19~$\mu$m. The continuum also
drops by about 10\% near 1.50~$\mu$m, or 1.1~$\mu$m in the rest frame, which
is consistent with the CN band of evolved stars \citep[see, e.g.,][]{Maraston2005,Riffel2007,Riffel2015,Lu2025}. 

\noindent $\bullet$ \textit{$z=0.567$.} 
This galaxy has $m_{158}=18.4$. 
We identify the TiO band at rest-frame 7150~\AA\ (1.12~$\mu$m) and the Ca\,{\sc ii} triplet
(1.33--1.36~$\mu$m).  

\noindent $\bullet$ \textit{$z=2.337$.} 
This galaxy is much fainter at $m_{158}=21.4$, with a
signal-to-noise ratio of about 3 per pixel. 
The flux rises by a factor of about 2.5 between 1.25 and 1.33~$\mu$m, which we identify as the
Balmer/4000~\AA\ break. 
Two absorption features at 1.323 and 1.370~$\mu$m
match the expected positions of Ca\,{\sc ii}~H blended with H$\epsilon$, and
of H$\delta$. 
However, another absorption feature at 1.571~$\mu$m, also present in
both passes, does not correspond to any strong line at this redshift.

\section{Example Science Cases with Roman Spectroscopy} \label{sec:science}

\subsection{A Search for Protocluster Candidates} \label{sec:protoclusters}

\begin{figure*}
    \centering
    \includegraphics[width=0.9\linewidth]{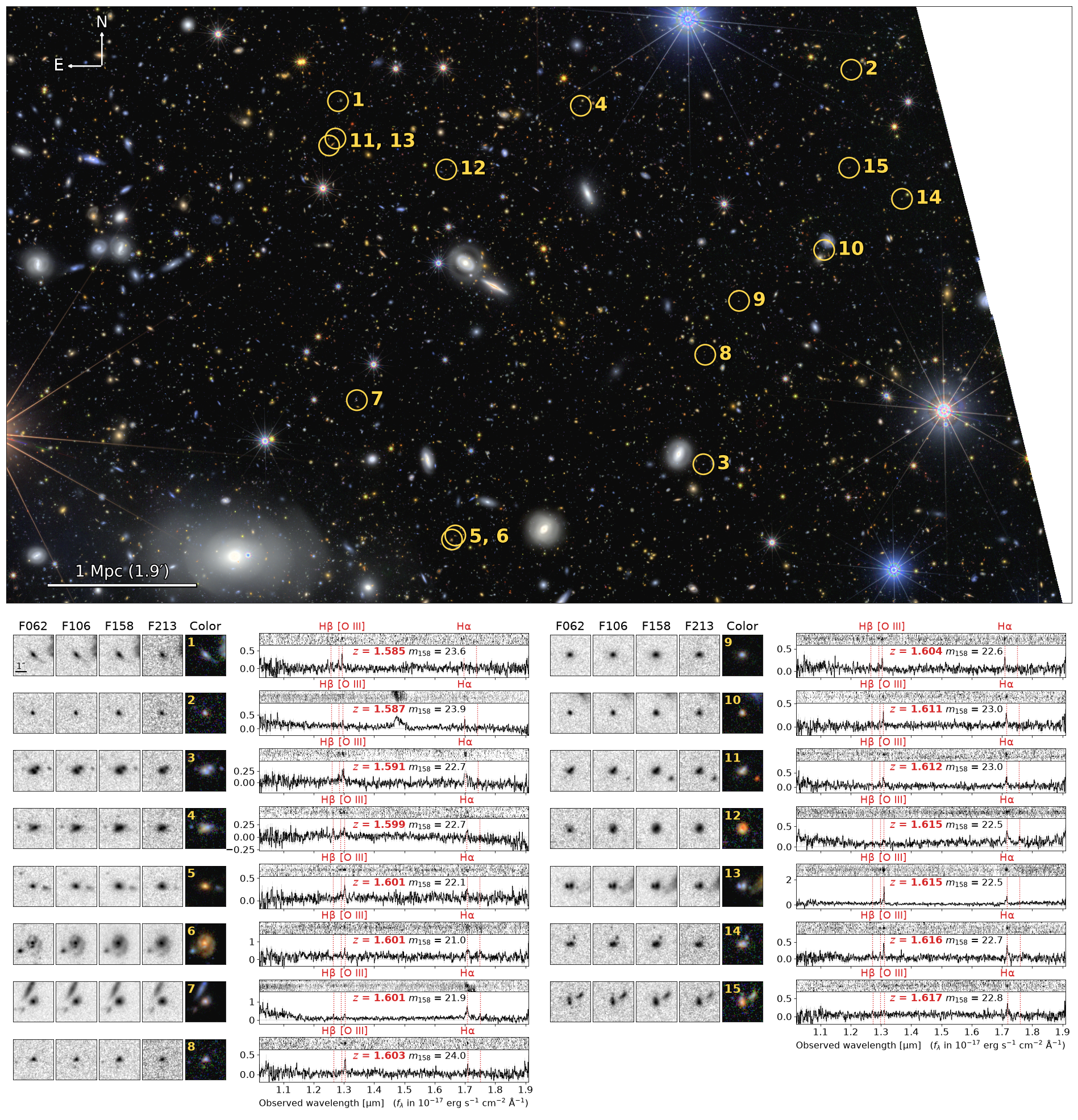}
    \caption{
    The protocluster candidate at $z\approx1.60$. 
    {\it Top}: 
    color composites of the F062, F106, and F158 images. 
    The 15 member galaxies are circled and numbered in 
    the order of increasing redshift 
    (see Table~\ref{tab:protocluster}). 
    {\it Bottom}: image stamps, 2D and 1D spectra of the member galaxies, 
    with the same layout as in Figure~\ref{fig:showcase_emlines}. 
    }
    \label{fig:z16-protoclusters}
\end{figure*}

\begin{figure*}
    \centering
    \includegraphics[width=0.9\linewidth]{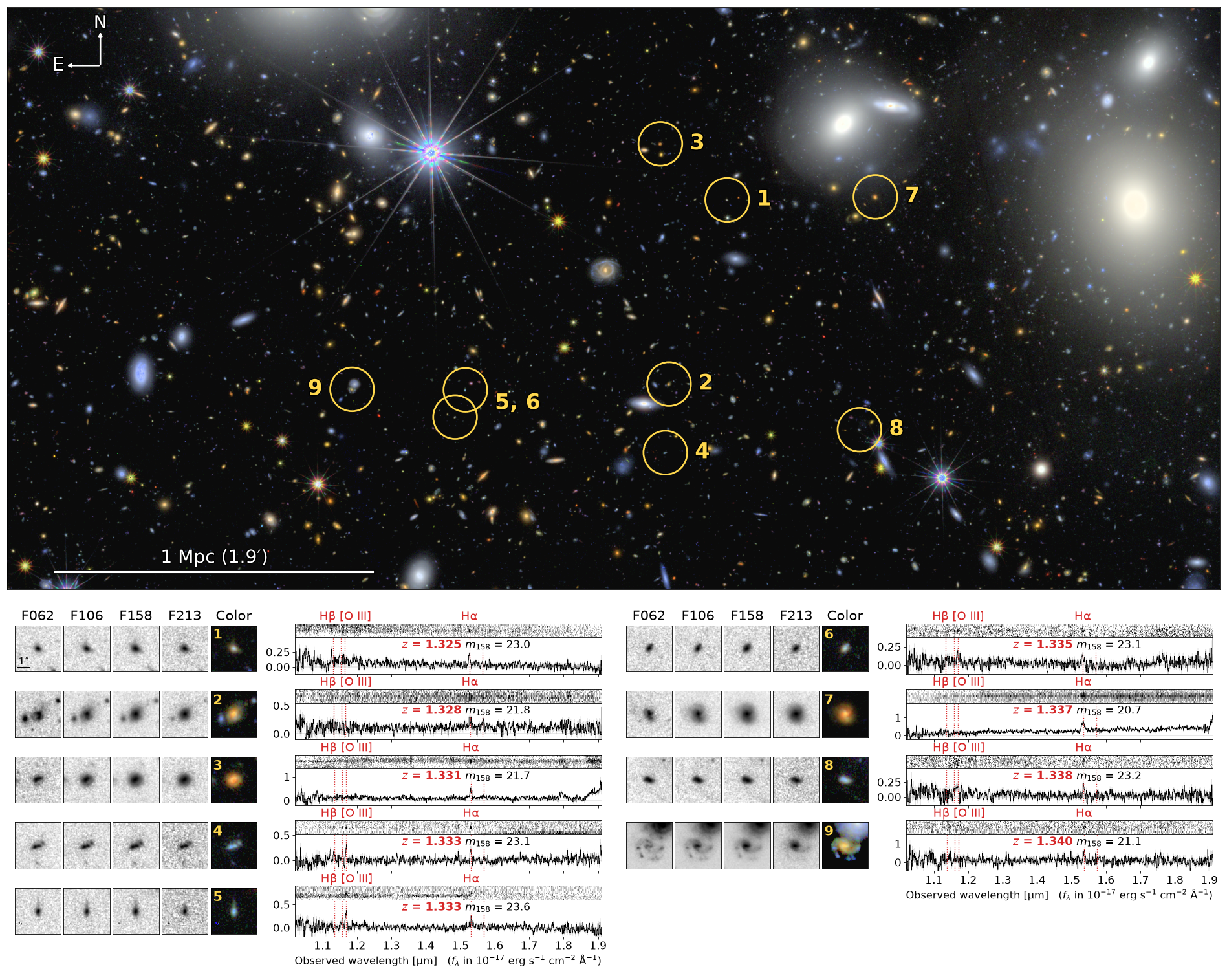}
    \caption{
    Similar to Figure~\ref{fig:z16-protoclusters} but for the protocluster candidate at $z\approx1.33$. 
    }
    \label{fig:z133-protoclusters}
\end{figure*}

Galaxy clusters are the most massive and gravitationally bound structures, 
and their abundance constrains cosmology \citep[][]{Allen2011}. 
At $z\gtrsim1.5$, most of them are still assembling,  
and their progenitors are often identified as overdensities of galaxies that extend over a few Mpc \citep[][]{Chiang2013,Overzier2016}. 
These protoclusters are estimated to be hosting $\sim20\%$ of the cosmic star formation at $z=2$ \citep[][]{Chiang2017}, 
and they show how the environment acts on galaxies 
while a cluster is still assembling. 
However, X-ray and Sunyaev--Zel'dovich surveys select only 
the most massive systems, 
and most known protoclusters were found around tracers such as radio galaxies or in small deep fields \citep[e.g.,][]{Overzier2016}. 
A uniform sample requires spectroscopic redshifts over a wide area. 

For Roman, a single WFI pointing covers 0.282~deg$^2$, which is already tens of Mpc on a side at $z\sim1.5$, 
and its prism and grism can both measure redshifts for the emission-line galaxies 
without preselection of targets. 
At $1.03<z<1.90$, both H$\alpha$ and [O~{\sc iii}] are within the grism bandpass (see Figure~\ref{fig:z-dist}). 

As examples, we report two protocluster candidates at $z\approx1.60$ and $z\approx1.33$, respectively. 

\textit{Protocluster candidate at $z\approx1.60$. }
This overdensity lies near the western edge of the field, 
which contains 15 galaxies within $5'$ ($\sim2.6$~Mpc) centered at R.A.~$=52\fdg314745$, Decl.~$=-52\fdg446667$ 
and within $\Delta v=2000$~km~s$^{-1}$ of $z=1.601$ 
(see Table~\ref{tab:protocluster} and Figure~\ref{fig:z16-protoclusters}). 
The redshifts of all these 15 galaxies were determined using multiple emission lines, and they span $z=1.585$--1.617. 
Outside this region, only 23 other multi-line redshifts in the entire field fall in the same redshift interval: 
if we scale by the number of these multi-line redshifts in the entire field, 
we would expect about only 2 galaxies instead of 15. 

To estimate how often such a concentration arises by chance, 
we randomly shifted the redshifts among the 1,090 multi-line objects for 100,000 times. 
This preserves the redshift distribution and the sky coverage of the sample. 
In each realization, we counted the sources within $5\arcmin$ and $\pm2000$~km~s$^{-1}$ of every source and took the largest number. 
A number of 15 galaxies within these criteria only appeared in 17 of the 100,000 realizations, 
i.e., the probability of such an overdensity happening by chance is less than 0.1\%. 

\textit{Protocluster candidate at $z\approx1.33$. }
This concentration is more compact (Figure~\ref{fig:z133-protoclusters}). 
It contains nine galaxies within $2\arcmin$ ($\sim1.0$~Mpc) of R.A.~$=52\fdg743364$, Decl.~$=-52\fdg633390$ and within $\Delta v=1000$~km~s$^{-1}$ 
of $z=1.333$. 
For this protocluster candidate, however, only three of the member galaxies have redshifts based on multiple lines; 
in the other six member galaxies, a single line at $1.526$--1.536$\mu$m is identified as H$\alpha$ using the color criterion discussed in \S\ref{sec:lineid}. 
We repeated the same test above with all the redshifts (including the single-line ones) 
and also found that a concentration as rich as this one also arose in $<0.1\%$ of the realizations (11 times in 100,000 realizations). 
However, since the redshifts of 2/3 of the member galaxy candidates were determined using a single emission line, 
we deem this protocluster candidate less reliable than the one at $z\approx 1.60$.

\begin{deluxetable*}{rccccrccc}
\tablecaption{Coordinates and redshifts of members of the two candidate protoclusters.
\label{tab:protocluster}}
\tablehead{\colhead{No.} & \colhead{R.A.} & \colhead{Decl.} & \colhead{$z$} & \colhead{} & \colhead{No.} & \colhead{R.A.} & \colhead{Decl.} & \colhead{$z$} \\
\colhead{} & \colhead{(deg)} & \colhead{(deg)} & \colhead{} & \colhead{} & \colhead{} & \colhead{(deg)} & \colhead{(deg)} & \colhead{}}
\startdata
\multicolumn{4}{c}{$z\approx1.60$} & & \multicolumn{4}{c}{$z\approx1.33$} \\
1 & 52.43792 & $-52.41516$ & $1.585\pm0.001$ & & 1\tablenotemark{a} & 52.72860 & $-52.61964$ & $1.325\pm0.001$ \\
2 & 52.25420 & $-52.40571$ & $1.587\pm0.001$ & & 2\tablenotemark{a} & 52.73778 & $-52.63845$ & $1.328\pm0.001$ \\
3\tablenotemark{b} & 52.30384 & $-52.49273$ & $1.591\pm0.001$ & & 3\tablenotemark{a} & 52.73994 & $-52.61406$ & $1.331\pm0.001$ \\
4 & 52.35085 & $-52.41498$ & $1.599\pm0.001$ & & 4 & 52.73819 & $-52.64543$ & $1.333\pm0.001$ \\
5 & 52.39235 & $-52.50955$ & $1.601\pm0.001$ & & 5 & 52.77186 & $-52.63940$ & $1.333\pm0.001$ \\
6 & 52.39351 & $-52.51046$ & $1.601\pm0.001$ & & 6 & 52.77350 & $-52.64218$ & $1.335\pm0.001$ \\
7 & 52.42878 & $-52.48044$ & $1.601\pm0.001$ & & 7\tablenotemark{a} & 52.70381 & $-52.61907$ & $1.337\pm0.001$ \\
8 & 52.30412 & $-52.46880$ & $1.603\pm0.001$ & & 8\tablenotemark{a} & 52.70576 & $-52.64274$ & $1.338\pm0.001$ \\
9 & 52.29245 & $-52.45684$ & $1.604\pm0.001$ & & 9\tablenotemark{a} & 52.79082 & $-52.63954$ & $1.340\pm0.001$ \\
10 & 52.26237 & $-52.44527$ & $1.611\pm0.001$ & & & & & \\
11 & 52.43853 & $-52.42335$ & $1.612\pm0.001$ & & & & & \\
12 & 52.39854 & $-52.42958$ & $1.615\pm0.001$ & & & & & \\
13 & 52.44073 & $-52.42491$ & $1.615\pm0.001$ & & & & & \\
14 & 52.23490 & $-52.43367$ & $1.616\pm0.001$ & & & & & \\
15 & 52.25413 & $-52.42715$ & $1.617\pm0.001$ & & & & &
\enddata
\tablenotetext{a}{Redshift based on a single line identified as H$\alpha$.}
\tablenotetext{b}{Blended with another source. }
\end{deluxetable*}

We regard both structures as candidates only since 
our sample only includes galaxies with detected emission lines. 
Deeper spectroscopy around these positions is needed to confirm the members and to test whether the structures are real. 
Nevertheless, these two examples show that a single deep Roman grism field 
can provide the redshifts needed to identify protocluster candidates at $z>1$.

\subsection{A Search for Absorption-line Galaxies and Prospects for Quiescent Galaxy Studies} \label{sec:alg}

A redshift sample based on emission lines misses galaxies that have ceased forming stars, 
whose fraction among the massive galaxies increases rapidly at $1\lesssim z\lesssim 2$ \citep[][]{Muzzin2013,Madau2014}. 
Their absorption lines provide not only the redshift, 
but also the age and metallicity of the stellar population, 
which constrain when and how the star formation ended and cannot be obtained reliably from photometry alone. 
Currently, such measurements exist mainly for galaxies at low redshifts \citep[e.g.,][]{vanderwel2021}, 
but only for a few tens at $z>1$, 
where the features are redshifted into near-infrared \citep[e.g.,][]{Belli2019,Beverage2024}. 
Absorption-line redshifts can also enable the finding of quiescent members of galaxy clusters and groups, 
which an emission-line-only sample misses \citep[e.g.,][]{Newman2024}. 
The Roman grism surveys will cover these features at $z>1$ over a large area 
and here we use the Roman commissioning data to explore what can be measured. 

Figure~\ref{fig:absorption} shows three examples of galaxies whose redshifts were determined using the absorption features. 
However, at the current depth, most individual spectra are too noisy for a detailed analysis, 
and we therefore stacked the spectra of bright ALGs. 
We selected 55 galaxies at $0.16<z<0.45$ (median $z=0.41$) measured as described in \S\ref{sec:showcase_abs}, which have $m_{158}=16.6$--19.3. 
We then normalized each spectrum and shifted it to the rest frame, 
and averaged them to generate the stacked spectrum. 

\begin{figure}
    \centering
    \includegraphics[width=0.99\linewidth]{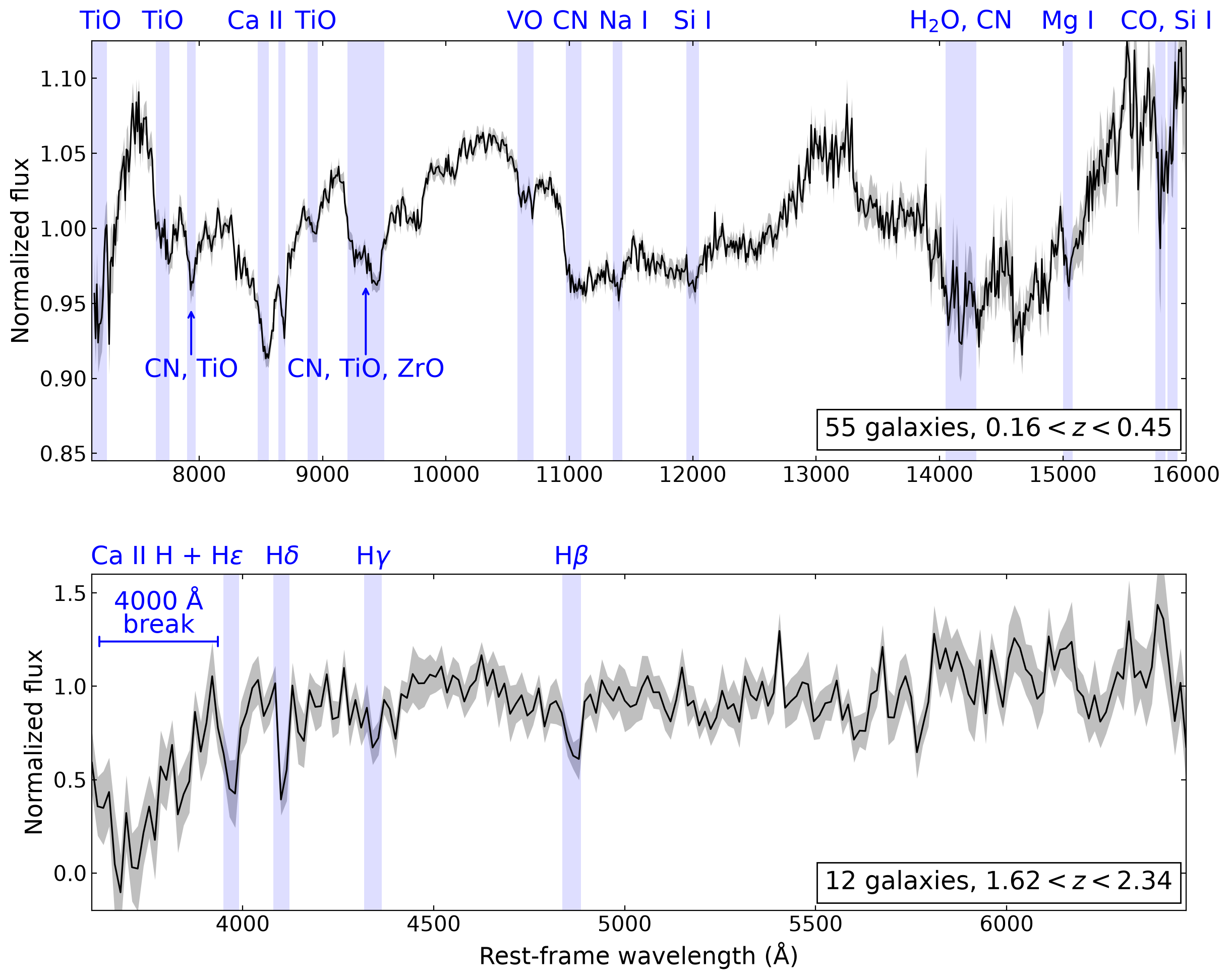}
    \caption{Stacked spectra of absorption line galaxies.
    Top: 55 galaxies at $0.16<z<0.45$ (median $z=0.41$).
    Bottom: 12 galaxies with $m_{158}=20.6$--22.1 
    and at $z=1.62$--2.34 (median $z=1.89$). 
    Key absorption features identified in the stacked spectra are labeled in blue. 
}
    \label{fig:abs_stack}
\end{figure}

The stacked spectrum covers 7130--16000\AA $\,$in the rest frame (Figure~\ref{fig:abs_stack}, top panel), 
and it shows the TiO bands, the Ca~{\sc ii} triplet, the blend of CN, TiO, and ZrO at 0.93$\mu$m, VO at 1.06$\mu$m, 
the CN band at 1.1$\mu$m, 
Na~{\sc i} at 1.14$\mu$m, Si~{\sc i} at 1.20$\mu$m, 
and the H$_2$O and CN band at 1.4~$\mu$m. 
At the red end, Mg~{\sc i} at 1.50~$\mu$m, CO at
1.58~$\mu$m, and Si~{\sc i} at 1.59~$\mu$m can also be clearly seen.
Among them, the TiO, CN, and H$_2$O bands are produced by cool giant stars \citep[][]{Riffel2015}. 

At $z\gtrsim1.5$, the Balmer/4000\AA\ break Ca\,{\sc ii}~H and K, 
and the Balmer lines enter the wavelength range of the grism. 
We selected 12 galaxies with $m_{158}=20.6$--22.1 
and at $z=1.62$--2.34 (median $z=1.89$), 
and stacked them in the same way as for the ones at low redshifts. 
The stacked spectrum covers 3600--6500\AA\ and is shown in the bottom panel of Figure~\ref{fig:abs_stack}. 
It shows a strong Balmer/4000\AA\ break, where the flux density at 3600--3850\AA\ is $\sim70\%$ lower than that at 4000--4100\AA. 
The blend of Ca\,{\sc ii}~H and H$\epsilon$, and the Balmer
lines H$\delta$, H$\gamma$, and H$\beta$, can be detected. 
With only 12 galaxies, the stack is too noisy to solidly measure ages and metallicities. 
A larger sample could constrain them at the epoch when many massive galaxies stopped forming stars. 
The redshifts would also add the quiescent members to structures 
such as those in \S\ref{sec:protoclusters}, 
currently only identified from emission-line galaxies.

\section{Discussion: Prospects for Roman Spectroscopic Surveys} \label{sec:sci_future}

Both science cases we presented in \S\ref{sec:science} 
require a search in large data sets. 
Our two potential protoclusters from a single field in \S\ref{sec:protoclusters} and the absorption-line analysis in \S\ref{sec:alg} are limited to small samples. 
The Roman Core Community Surveys will provide the large data sets \citep[][]{ROTAC2025} needed for definitive galaxy evolution studies, in addition to meeting the Roman primary mission objectives in cosmology.  

The Roman GRS,
which is the spectroscopic component of the medium tier of the High Latitude Wide Area Survey (HLWAS), 
will cover 2,415~deg$^2$ with the grism and with imaging in F106, F129, and F158. 
The grism exposure time of about 1.5ks is comparable to the median of 1.7ks in the Abell~3128 data, 
but the area is several thousand times larger. 
The search for overdensities in \S\ref{sec:protoclusters} can therefore 
be extended with the same method. 
Over such an area, protoclusters are more likely to be fully included  
and the density field can be measured on larger scales. 
In addition, for galaxies without emission lines, 
the main limitation to obtaining their redshifts is the depth
of the spectroscopic observation. 
Simulations of an earlier design of this survey showed that 
redshifts of at least half of the quiescent galaxies at $m_{158}<20.2$ can be recovered \citep[][]{Guo2025}. 
Therefore, the medium tier will provide large samples of bright ALGs like those in the low-$z$ stack of \S\ref{sec:alg}. 
The deep tier of HLWAS (19.2~deg$^2$) is required to calibrate the 2,415 deg$^2$ Roman GRS; it will have grism exposures $8\times$ longer than the Roman GRS 
and imaging in seven bands, 
which is better suited to observe the fainter quiescent  galaxies at $z\gtrsim1.5$. 

In addition, the High Latitude Time Domain Survey (HLTDS) 
will obtain prism spectra over 4.5~deg$^2$ with 900s integration time per visit, 
and over 0.56~deg$^2$ with 3.6ks integration time per visit, 
and repeated over two years. 
The co-added spectra will be much deeper than what is achieved in the commissioning data in Abell~3128. 
The resolution of the prism is lower than that of the grism, 
and the redshifts will be less precise. 
However, such redshift accuracy is still sufficient for identifying protoclusters. 
For ALGs, broad features such as the Balmer/4000\AA $\,$break do not require a high resolution. 
Therefore, HLTDS, while being a survey focusing on time-domain science, 
could additionally provide redshifts of faint, quiescent members of structures such as those in \S\ref{sec:protoclusters}, 
but over an area about $10\times$ larger than Abell~3128. 

Deeper grism spectra will also be available in smaller fields 
from the General Astrophysics Surveys (GAS) programs. 
The Grism Reionization And Cosmic Evolution survey (GRACE; Roman PID 2003; PI S.~Malhotra) 
will observe 1.5~deg$^2$ for more than 40~hr 
and is expected to reach a $5\sigma$ line flux of $10^{-17}$~erg~s$^{-1}$~cm$^{-2}$. 
The Roman self-calibration field, which is at Roman's north continuous viewing zone, 
will also provide very deep prism and grism spectroscopy several years into the Roman science operation.

\section{Summary} \label{sec:summary}

We have presented a first look at the slitless spectroscopy of the Roman WFI 
based on the grism observations of the Abell~3128 field observed 
during the commissioning phase. 
The data consists of 18 exposures of 190s each in two passes 
with position angles differing by $10\arcdeg$, 
and the median integration time over the entire field is 1712s. 
We reduced the data with our own algorithm, the {\sc Roman Disperser On Sky} ({\sc RDOS}), 
starting from the Level~2 count-rate frames. 
After the pointing of each frame is refined with field stars, 
the residual scatter of the spectral traces across dispersion is $\sim0.14$~pixel. 
Of the 70,323 sources with $m_{158}\leq24$, 
57,755 have spectra in at least two exposures, 
and the 42,244 galaxies ({\tt CLASS\_STAR~$\leq0.8$}) 
with spectra in both passes form our parent sample. 
Contamination from neighboring sources is the main systematic effect in these spectra. 
Therefore, we required that emission lines used for determining redshifts 
are verified in the 2D spectra of both passes. 
We measured redshifts for 1,874 galaxies: 
1,090 are secure measurements based on multiple emission lines, 
and 784 are based on a single emission line identified as H$\alpha$ or [O~{\sc iii}] from the broadband colors. 
Together, their redshifts span $z=0.02$--3.16 with a median redshift of 1.28. 
The redshift catalog is released with this paper (Appendix~\ref{sec:z_cat}). 

We limited the analysis to $m_{158}\leq24$. 
While fainter sources would add few reliable redshifts, spurious lines, on the other hand, occur more frequently. 
As a result, the fraction of sources with a redshift decreases from 7\% at $21<m_{158}<22$ to 3\% at $23.5<m_{158}<24$, 
while the estimated fraction of spurious lines among them
increases from 2\% to 6--9\%, 
and is expected to be higher still for fainter sources.

We presented two significant example science cases. 
First, 
we identified two protocluster candidates: 
one at $z\approx1.60$ with 15 spectroscopically confirmed member galaxies with multi-line redshifts within $5\arcmin$ and $\Delta v=2000$~km~s$^{-1}$,
and another at $z\approx1.33$ with 
nine candidate member galaxies (three with multi-line redshifts and six with single-line redshifts provisionally identified as H$\alpha$) within $2\arcmin$ and $\Delta v=1000$~km~s$^{-1}$. 
Second, we showed the feasibility of using Roman grism spectra to search for absorption line galaxies (ALGs). 
The stack of 55 bright galaxies at $0.16<z<0.45$ shows the Ca\,{\sc ii} triplet and the
molecular bands of TiO, CN, VO, and H$_2$O, 
and the stack of 12 galaxies at $z=1.62$--2.34 shows a strong Balmer/4000~\AA\ break and Balmer absorption lines. 
Both cases are limited by the size of a single field. 
The exposure time of the data in Abell~3128 is comparable to that of the Roman GRS, 
which will cover 2,415~deg$^2$ with the grism, so that the same analyses can be applied to an area several thousand times larger. 
The deep tier of the HLWAS, the prism spectra of the HLTDS, and deeper grism programs such as GRACE will extend galaxy evolution studies to even fainter objects. 

Our results demonstrate that the Roman grism has already delivered spectra suitable for science during commissioning, 
and give a first indication of what Roman spectroscopy can contribute to studies of galaxy evolution in addition to its primary goals in cosmology. 
The spectra and redshifts presented here can also be used to validate the Roman Grism-prism Data Processing System (GDPS) pipeline, tasked with processing all Roman spectroscopic data in a timely manner.

\begin{acknowledgments}

We gratefully acknowledge funding from NASA Grant \#80NSSC24M0021, ``Project Infrastructure for the Roman Galaxy Redshift Survey".
K.G. acknowledges support from Australian Research Council Laureate Fellowship FL180100060.
This work is based on observations made with the NASA Nancy Grace Roman Space Telescope 
during its commissioning phase, 
and obtained from the Mikulski Archive for Space Telescopes (MAST) at the Space Telescope Science Institute (STScI). 
The Roman mission is managed by NASA Goddard Space Flight Center, 
with science operations at STScI and science support at the Roman Science Support Center at Caltech/IPAC. 
All the Roman WFI imaging and grism data of Abell~3128 used in this paper (program 1061) can be accessed via
\dataset[doi:10.17909/mzvt-g802]{https://doi.org/10.17909/mzvt-g802}.

\end{acknowledgments}

\appendix
\counterwithin{figure}{section}
\counterwithin{table}{section}

\section{Redshift Catalog in Abell~3128} \label{sec:z_cat}

We present the redshifts measured in this work in the form of a catalog. 
Table~\ref{tab:zcat} describes its columns, and 
Table~\ref{tab:zcat_example} shows two example rows for each rank. 
The catalog contains 2,101 sources, and 
2,051 of them are galaxies of the parent sample (\S\ref{sec:grism-data}), 
including 68 with redshifts measured from absorption features. 
Among the 50 not from the parent sample, 17 are unresolved sources (\texttt{CLASS\_STAR~$>0.8$}) 
and 33 are galaxies whose spectrum is only partial in one of the two passes. 
We included all these extra sources in the catalog for completeness.

Each redshift has a rank reflecting how it was obtained and the reliability of the value. 
\begin{itemize}
    \item Rank A (1,115 sources): 
    the redshift is based on multiple lines and the solution is solid (\S\ref{sec:lineid}). Three or more lines are identified in 472 of these objects. 
    \item Rank B (111 sources): 
    the redshift is based on multiple lines, but a second solution with two or more lines reaches at least 85\% of the best score. 
    These sources were rejected in \S\ref{sec:lineid} 
    and are not part of the sample of \S\ref{sec:zsample}. 
    We list them here because they have a verified line. 
    \item Rank C (807 sources): 
    the redshift is based on a single emission line assumed to be H$\alpha$ (709 sources) or [O~{\sc iii}]$\lambda5007$ (98 sources), determined using the color selection from Eq.~(\ref{eq:ha-oiii-cut}), and is less reliable than a multi-line measurement. 
    \item Rank D (68 sources): 
    the source has no emission-line redshift, and the redshift is measured from the stellar absorption features; 
    these redshifts are less reliable than those from multiple emission lines and should be used with caution. 
\end{itemize}

As mentioned above, sources with {\tt CLASS\_STAR}~$>0.8$ are not in the parent sample. 
However, this criterion selects quasars as well as stars. 
After inspecting their spectra visually, we list redshifts for 17 of them, 
nine with Rank A and eight with Rank C. 
Two of them are shown and framed in blue in Figure~\ref{fig:showcase_emlines}.

\begin{deluxetable*}{lll}
\tabletypesize{\footnotesize}
\tablecaption{Columns of the redshift catalog.
\label{tab:zcat}}
\tablehead{\colhead{Column} & \colhead{Unit} & \colhead{Description}}
\startdata
\texttt{id} & & Source ID \\
\texttt{ra}, \texttt{dec} & deg & Source coordinates (ICRS) \\
\texttt{m\_062}, \texttt{m\_106}, \texttt{m\_158}, \texttt{m\_213} & mag & Kron magnitude in F062, F106, F158, and F213 \\
\texttt{em\_062}, \texttt{em\_106}, \texttt{em\_158}, \texttt{em\_213} & mag & Magnitude error \\
\texttt{r50} & arcsec & Half-light radius in F158 \\
\texttt{class\_star} & & Stellarity index in F158 \\
\texttt{t\_exp} & s & Total on-source grism exposure time \\
\texttt{z\_spec} & & Redshift \\
\texttt{z\_spec\_err} & & $1\sigma$ uncertainty of the redshift \\
\texttt{z\_spec\_rank} & & Rank of the redshift: A, B, C, or D \\
\texttt{n\_lines} & & Number of identified emission lines (0 for Rank D) \\
\texttt{in\_parent} & & 1 if the source belongs to the parent sample, 0 otherwise
\enddata
\tablecomments{The catalog contains 2,101 sources: 1,115 with rank A, 111 with rank B, 807 with rank C, and 68 with rank D.}
\end{deluxetable*}

\begin{deluxetable*}{lcccccccccccccccccc}
\tabletypesize{\scriptsize}
\tablecolumns{19}
\setlength{\tabcolsep}{2.5pt}
\tablecaption{Example rows of the redshift catalog, two for each rank. The columns are described in Table~\ref{tab:zcat}. 
\label{tab:zcat_example}}
\tablehead{\colhead{\texttt{id}} & \colhead{\texttt{ra}} & \colhead{\texttt{dec}} & \colhead{\texttt{m\_062}} & \colhead{\texttt{em\_062}} & \colhead{\texttt{m\_106}} & \colhead{\texttt{em\_106}} & \colhead{\texttt{m\_158}} & \colhead{\texttt{em\_158}} & \colhead{\texttt{m\_213}} & \colhead{\texttt{em\_213}} \\
\colhead{} & \colhead{(deg)} & \colhead{(deg)} & \colhead{(mag)} & \colhead{(mag)} & \colhead{(mag)} & \colhead{(mag)} & \colhead{(mag)} & \colhead{(mag)} & \colhead{(mag)} & \colhead{(mag)}}
\startdata
A3128\_013916 & 52.739120 & $-$53.011445 & 21.676 & 0.003 & 20.453 & 0.003 & 19.934 & 0.002 & 19.638 & 0.003 \\
A3128\_013982 & 52.737780 & $-$53.009824 & 23.393 & 0.008 & 22.985 & 0.012 & 22.804 & 0.010 & 22.743 & 0.027 \\
A3128\_026557 & 52.699947 & $-$52.977662 & 23.130 & 0.007 & 22.413 & 0.007 & 22.241 & 0.006 & 22.234 & 0.017 \\
A3128\_027087 & 52.769184 & $-$52.976905 & 24.532 & 0.024 & 23.485 & 0.020 & 22.915 & 0.012 & 22.815 & 0.032 \\
A3128\_015389 & 52.710867 & $-$53.005373 & 23.481 & 0.008 & 22.644 & 0.008 & 22.424 & 0.007 & 22.384 & 0.019 \\
A3128\_015430 & 52.721728 & $-$53.006302 & 23.841 & 0.016 & 22.082 & 0.007 & 21.295 & 0.004 & 20.903 & 0.007 \\
A3128\_038674 & 52.407003 & $-$52.956387 & 19.628 & 0.001 & 18.304 & 0.001 & 17.769 & 0.001 & 17.524 & 0.001 \\
A3128\_067666 & 52.547091 & $-$52.885983 & 25.552 & 0.044 & 23.048 & 0.010 & 21.553 & 0.003 & 21.201 & 0.005 \\
\hline
\multicolumn{1}{c}{\texttt{id}} & \texttt{r50} & \texttt{class\_star} & \texttt{t\_exp} & \texttt{z\_spec} & \multicolumn{2}{c}{\texttt{z\_spec\_err}} & \multicolumn{2}{c}{\texttt{z\_spec\_rank}} & \texttt{n\_lines} & \texttt{in\_parent} \\
 & (arcsec) &  & (s) &  & \multicolumn{2}{c}{} & \multicolumn{2}{c}{} &  &  \\
\hline
A3128\_013916 & 0.325 & 0.029 & 1141 & 0.58659 & \multicolumn{2}{c}{0.00089} & \multicolumn{2}{c}{A} & 2 & 1 \\
A3128\_013982 & 0.214 & 0.029 & 1141 & 0.84182 & \multicolumn{2}{c}{0.00117} & \multicolumn{2}{c}{A} & 2 & 1 \\
A3128\_026557 & 0.233 & 0.029 & 761 & 1.25309 & \multicolumn{2}{c}{0.00082} & \multicolumn{2}{c}{B} & 3 & 1 \\
A3128\_027087 & 0.271 & 0.029 & 1522 & 1.67450 & \multicolumn{2}{c}{0.00180} & \multicolumn{2}{c}{B} & 2 & 1 \\
A3128\_015389 & 0.251 & 0.030 & 761 & 1.11040 & \multicolumn{2}{c}{0.00107} & \multicolumn{2}{c}{C} & 1 & 1 \\
A3128\_015430 & 0.377 & 0.029 & 1141 & 1.26006 & \multicolumn{2}{c}{0.00115} & \multicolumn{2}{c}{C} & 1 & 1 \\
A3128\_038674 & 0.870 & 0.029 & 1522 & 0.44051 & \multicolumn{2}{c}{0.00432} & \multicolumn{2}{c}{D} & 0 & 1 \\
A3128\_067666 & 0.220 & 0.029 & 2473 & 1.90665 & \multicolumn{2}{c}{0.00872} & \multicolumn{2}{c}{D} & 0 & 1
\enddata
\end{deluxetable*}

\bibliography{sample631}{}

@ARTICLE{Spergel2015,
       author = {{Spergel}, D. and {Gehrels}, N. and {Baltay}, C. and {Bennett}, D. and {Breckinridge}, J. and {Donahue}, M. and {Dressler}, A. and {Gaudi}, B.~S. and {Greene}, T. and {Guyon}, O. and et al.},
        title = "{Wide-Field InfrarRed Survey Telescope-Astrophysics Focused Telescope Assets WFIRST-AFTA 2015 Report}",
      journal = {arXiv e-prints},
         year = 2015,
        month = mar,
          eid = {arXiv:1503.03757},
        pages = {arXiv:1503.03757},
          doi = {10.48550/arXiv.1503.03757},
archivePrefix = {arXiv},
       eprint = {1503.03757},
 primaryClass = {astro-ph.IM},
       adsurl = {https://scixplorer.org/abs/2015arXiv150303757S}
}

@ARTICLE{vanderwel2021,
       author = {{van der Wel}, Arjen and {Bezanson}, Rachel and {D'Eugenio}, Francesco and {Straatman}, Caroline and {Franx}, Marijn and {van Houdt}, Josha and {Maseda}, Michael V. and {Gallazzi}, Anna and {Wu}, Po-Feng and {Pacifici}, Camilla and et al.},
        title = "{The Large Early Galaxy Astrophysics Census (LEGA-C) Data Release 3: 3000 High-quality Spectra of K$_{s}$-selected Galaxies at z > 0.6}",
      journal = {\apjs},
         year = 2021,
        month = oct,
       volume = {256},
       number = {2},
          eid = {44},
        pages = {44},
          doi = {10.3847/1538-4365/ac1356},
archivePrefix = {arXiv},
       eprint = {2108.00744},
 primaryClass = {astro-ph.GA},
       adsurl = {https://scixplorer.org/abs/2021ApJS..256...44V}
}

@ARTICLE{Newman2024,
       author = {{Newman}, Andrew B. and {Ellis}, Richard S. and {Andreon}, Stefano and {Treu}, Tommaso and {Raichoor}, Anand and {Trinchieri}, Ginevra},
        title = "{Spectroscopic Confirmation of the Rich z = 1.80 Galaxy Cluster JKCS 041 using the WFC3 Grism: Environmental Trends in the Ages and Structure of Quiescent Galaxies}",
      journal = {\apj},
         year = 2014,
        month = jun,
       volume = {788},
       number = {1},
          eid = {51},
        pages = {51},
          doi = {10.1088/0004-637X/788/1/51},
archivePrefix = {arXiv},
       eprint = {1310.6754},
 primaryClass = {astro-ph.CO},
       adsurl = {https://scixplorer.org/abs/2014ApJ...788...51N}
}

@ARTICLE{Allen2011,
       author = {{Allen}, Steven W. and {Evrard}, August E. and {Mantz}, Adam B.},
        title = "{Cosmological Parameters from Observations of Galaxy Clusters}",
      journal = {\araa},
         year = 2011,
        month = sep,
       volume = {49},
       number = {1},
        pages = {409-470},
          doi = {10.1146/annurev-astro-081710-102514},
archivePrefix = {arXiv},
       eprint = {1103.4829},
 primaryClass = {astro-ph.CO},
       adsurl = {https://scixplorer.org/abs/2011ARA&A..49..409A}
}

@ARTICLE{Chiang2017,
       author = {{Chiang}, Yi-Kuan and {Overzier}, Roderik A. and {Gebhardt}, Karl and {Henriques}, Bruno},
        title = "{Galaxy Protoclusters as Drivers of Cosmic Star Formation History in the First 2 Gyr}",
      journal = {\apjl},
         year = 2017,
        month = aug,
       volume = {844},
       number = {2},
          eid = {L23},
        pages = {L23},
          doi = {10.3847/2041-8213/aa7e7b},
archivePrefix = {arXiv},
       eprint = {1705.01634},
 primaryClass = {astro-ph.GA},
       adsurl = {https://scixplorer.org/abs/2017ApJ...844L..23C}
}

@ARTICLE{Momcheva2016,
       author = {{Momcheva}, Ivelina G. and {Brammer}, Gabriel B. and {van Dokkum}, Pieter G. and {Skelton}, Rosalind E. and {Whitaker}, Katherine E. and {Nelson}, Erica J. and {Fumagalli}, Mattia and {Maseda}, Michael V. and {Leja}, Joel and {Franx}, Marijn and et al.},
        title = "{The 3D-HST Survey: Hubble Space Telescope WFC3/G141 Grism Spectra, Redshifts, and Emission Line Measurements for \raisebox{-0.5ex}\textasciitilde 100,000 Galaxies}",
      journal = {\apjs},
         year = 2016,
        month = aug,
       volume = {225},
       number = {2},
          eid = {27},
        pages = {27},
          doi = {10.3847/0067-0049/225/2/27},
archivePrefix = {arXiv},
       eprint = {1510.02106},
 primaryClass = {astro-ph.GA},
       adsurl = {https://scixplorer.org/abs/2016ApJS..225...27M}
}

@ARTICLE{Akeson2019,
       author = {{Akeson}, Rachel and {Armus}, Lee and {Bachelet}, Etienne and {Bailey}, Vanessa and {Bartusek}, Lisa and {Bellini}, Andrea and {Benford}, Dominic and {Bennett}, David and {Bhattacharya}, Aparna and {Bohlin}, Ralph and et al.},
        title = "{The Wide Field Infrared Survey Telescope: 100 Hubbles for the 2020s}",
      journal = {arXiv e-prints},
         year = 2019,
        month = feb,
          eid = {arXiv:1902.05569},
        pages = {arXiv:1902.05569},
          doi = {10.48550/arXiv.1902.05569},
archivePrefix = {arXiv},
       eprint = {1902.05569},
 primaryClass = {astro-ph.IM},
       adsurl = {https://scixplorer.org/abs/2019arXiv190205569A}
}

@ARTICLE{Brammer2012,
       author = {{Brammer}, Gabriel B. and {van Dokkum}, Pieter G. and {Franx}, Marijn and {Fumagalli}, Mattia and {Patel}, Shannon and {Rix}, Hans-Walter and {Skelton}, Rosalind E. and {Kriek}, Mariska and {Nelson}, Erica and {Schmidt}, Kasper B. and et al.},
        title = "{3D-HST: A Wide-field Grism Spectroscopic Survey with the Hubble Space Telescope}",
      journal = {\apjs},
         year = 2012,
        month = jun,
       volume = {200},
       number = {2},
          eid = {13},
        pages = {13},
          doi = {10.1088/0067-0049/200/2/13},
archivePrefix = {arXiv},
       eprint = {1204.2829},
 primaryClass = {astro-ph.CO},
       adsurl = {https://scixplorer.org/abs/2012ApJS..200...13B}
}

@ARTICLE{Oesch2023,
       author = {{Oesch}, P.~A. and {Brammer}, G. and {Naidu}, R.~P. and {Bouwens}, R.~J. and {Chisholm}, J. and {Illingworth}, G.~D. and {Matthee}, J. and {Nelson}, E. and {Qin}, Y. and {Reddy}, N. and et al.},
        title = "{The JWST FRESCO survey: legacy NIRCam/grism spectroscopy and imaging in the two GOODS fields}",
      journal = {\mnras},
         year = 2023,
        month = oct,
       volume = {525},
       number = {2},
        pages = {2864-2874},
          doi = {10.1093/mnras/stad2411},
archivePrefix = {arXiv},
       eprint = {2304.02026},
 primaryClass = {astro-ph.GA},
       adsurl = {https://scixplorer.org/abs/2023MNRAS.525.2864O}
}

@ARTICLE{Wang2022,
       author = {{Wang}, Yun and {Zhai}, Zhongxu and {Alavi}, Anahita and {Massara}, Elena and {Pisani}, Alice and {Benson}, Andrew and {Hirata}, Christopher M. and {Samushia}, Lado and {Weinberg}, David H. and {Colbert}, James and et al.},
        title = "{The High Latitude Spectroscopic Survey on the Nancy Grace Roman Space Telescope}",
      journal = {\apj},
         year = 2022,
        month = mar,
       volume = {928},
       number = {1},
          eid = {1},
        pages = {1},
          doi = {10.3847/1538-4357/ac4973},
archivePrefix = {arXiv},
       eprint = {2110.01829},
 primaryClass = {astro-ph.CO},
       adsurl = {https://scixplorer.org/abs/2022ApJ...928....1W}
}

@ARTICLE{Kashino2023,
       author = {{Kashino}, Daichi and {Lilly}, Simon J. and {Matthee}, Jorryt and {Eilers}, Anna-Christina and {Mackenzie}, Ruari and {Bordoloi}, Rongmon and {Simcoe}, Robert A.},
        title = "{EIGER. I. A Large Sample of [O III]-emitting Galaxies at 5.3 < z < 6.9 and Direct Evidence for Local Reionization by Galaxies}",
      journal = {\apj},
         year = 2023,
        month = jun,
       volume = {950},
       number = {1},
          eid = {66},
        pages = {66},
          doi = {10.3847/1538-4357/acc588},
archivePrefix = {arXiv},
       eprint = {2211.08254},
 primaryClass = {astro-ph.GA},
       adsurl = {https://scixplorer.org/abs/2023ApJ...950...66K}
}

@ARTICLE{Treu2015,
       author = {{Treu}, T. and {Schmidt}, K.~B. and {Brammer}, G.~B. and {Vulcani}, B. and {Wang}, X. and {Brada{\v{c}}}, M. and {Dijkstra}, M. and {Dressler}, A. and {Fontana}, A. and {Gavazzi}, R. and et al.},
        title = "{The Grism Lens-Amplified Survey from Space (GLASS). I. Survey Overview and First Data Release}",
      journal = {\apj},
         year = 2015,
        month = oct,
       volume = {812},
       number = {2},
          eid = {114},
        pages = {114},
          doi = {10.1088/0004-637X/812/2/114},
archivePrefix = {arXiv},
       eprint = {1509.00475},
 primaryClass = {astro-ph.GA},
       adsurl = {https://scixplorer.org/abs/2015ApJ...812..114T}
}

@ARTICLE{Willott2022,
       author = {{Willott}, Chris J. and {Doyon}, Ren{\'e} and {Albert}, Loic and {Brammer}, Gabriel B. and {Dixon}, William V. and {Muzic}, Koraljka and {Ravindranath}, Swara and {Scholz}, Aleks and {Abraham}, Roberto and {Artigau}, {\'E}tienne and et al.},
        title = "{The Near-infrared Imager and Slitless Spectrograph for the James Webb Space Telescope. II. Wide Field Slitless Spectroscopy}",
      journal = {\pasp},
         year = 2022,
        month = feb,
       volume = {134},
       number = {1032},
          eid = {025002},
        pages = {025002},
          doi = {10.1088/1538-3873/ac5158},
archivePrefix = {arXiv},
       eprint = {2202.01714},
 primaryClass = {astro-ph.IM},
       adsurl = {https://scixplorer.org/abs/2022PASP..134b5002W}
}

@ARTICLE{Pirzkal2004,
       author = {{Pirzkal}, N. and {Xu}, C. and {Malhotra}, S. and {Rhoads}, J.~E. and {Koekemoer}, A.~M. and {Moustakas}, L.~A. and {Walsh}, J.~R. and {Windhorst}, R.~A. and {Daddi}, E. and {Cimatti}, A. and et al.},
        title = "{GRAPES, Grism Spectroscopy of the Hubble Ultra Deep Field: Description and Data Reduction}",
      journal = {\apjs},
         year = 2004,
        month = oct,
       volume = {154},
       number = {2},
        pages = {501-508},
          doi = {10.1086/422582},
archivePrefix = {arXiv},
       eprint = {astro-ph/0403458},
 primaryClass = {astro-ph},
       adsurl = {https://scixplorer.org/abs/2004ApJS..154..501P}
}

@ARTICLE{Atek2010,
       author = {{Atek}, H. and {Malkan}, M. and {McCarthy}, P. and {Teplitz}, H.~I. and {Scarlata}, C. and {Siana}, B. and {Henry}, A. and {Colbert}, J.~W. and {Ross}, N.~R. and {Bridge}, C. and et al.},
        title = "{The WFC3 Infrared Spectroscopic Parallel (WISP) Survey}",
      journal = {\apj},
         year = 2010,
        month = nov,
       volume = {723},
       number = {1},
        pages = {104-115},
          doi = {10.1088/0004-637X/723/1/104},
archivePrefix = {arXiv},
       eprint = {1005.4068},
 primaryClass = {astro-ph.CO},
       adsurl = {https://scixplorer.org/abs/2010ApJ...723..104A}
}

@ARTICLE{Riffel2007,
       author = {{Riffel}, R. and {Pastoriza}, M.~G. and {Rodr{\'\i}guez-Ardila}, A. and {Maraston}, C.},
        title = "{The First Detection of Near-Infrared CN Bands in Active Galactic Nuclei: Signature of Star Formation}",
      journal = {\apjl},
         year = 2007,
        month = apr,
       volume = {659},
       number = {2},
        pages = {L103-L106},
          doi = {10.1086/517999},
archivePrefix = {arXiv},
       eprint = {astro-ph/0703272},
 primaryClass = {astro-ph},
       adsurl = {https://scixplorer.org/abs/2007ApJ...659L.103R}
}

@ARTICLE{Maraston2005,
       author = {{Maraston}, Claudia},
        title = "{Evolutionary population synthesis: models, analysis of the ingredients and application to high-z galaxies}",
      journal = {\mnras},
         year = 2005,
        month = sep,
       volume = {362},
       number = {3},
        pages = {799-825},
          doi = {10.1111/j.1365-2966.2005.09270.x},
archivePrefix = {arXiv},
       eprint = {astro-ph/0410207},
 primaryClass = {astro-ph},
       adsurl = {https://scixplorer.org/abs/2005MNRAS.362..799M}
}

@ARTICLE{Riffel2015,
       author = {{Riffel}, Rog{\'e}rio and {Mason}, Rachel E. and {Martins}, Lucimara P. and {Rodr{\'\i}guez-Ardila}, Alberto and {Ho}, Luis C. and {Riffel}, Rogemar A. and {Lira}, Paulina and {Gonzalez Martin}, Omaira and {Ruschel-Dutra}, Daniel and {Alonso-Herrero}, Almudena and et al.},
        title = "{The stellar spectral features of nearby galaxies in the near infrared: tracers of thermally pulsing asymptotic giant branch stars?}",
      journal = {\mnras},
         year = 2015,
        month = jul,
       volume = {450},
       number = {3},
        pages = {3069-3079},
          doi = {10.1093/mnras/stv866},
archivePrefix = {arXiv},
       eprint = {1504.04218},
 primaryClass = {astro-ph.GA},
       adsurl = {https://scixplorer.org/abs/2015MNRAS.450.3069R}
}

@ARTICLE{Lu2025,
       author = {{Lu}, Shiying and {Daddi}, Emanuele and {Maraston}, Claudia and {Dickinson}, Mark and {Arrabal Haro}, Pablo and {Gobat}, Raphael and {Renzini}, Alvio and {Giavalisco}, Mauro and {Bagley}, Micaela B. and {Calabr{\`o}}, Antonello and et al.},
        title = "{Strong spectral features from asymptotic giant branch stars in distant quiescent galaxies}",
      journal = {Nature Astronomy},
         year = 2025,
        month = jan,
       volume = {9},
        pages = {128-140},
          doi = {10.1038/s41550-024-02391-9},
archivePrefix = {arXiv},
       eprint = {2403.07414},
 primaryClass = {astro-ph.GA},
       adsurl = {https://scixplorer.org/abs/2025NatAs...9..128L}
}

@ARTICLE{Guo2013,
       author = {{Guo}, Yicheng and {Ferguson}, Henry C. and {Giavalisco}, Mauro and {Barro}, Guillermo and {Willner}, S.~P. and {Ashby}, Matthew L.~N. and {Dahlen}, Tomas and {Donley}, Jennifer L. and {Faber}, Sandra M. and {Fontana}, Adriano and et al.},
        title = "{CANDELS Multi-wavelength Catalogs: Source Detection and Photometry in the GOODS-South Field}",
      journal = {\apjs},
         year = 2013,
        month = aug,
       volume = {207},
       number = {2},
          eid = {24},
        pages = {24},
          doi = {10.1088/0067-0049/207/2/24},
archivePrefix = {arXiv},
       eprint = {1308.4405},
 primaryClass = {astro-ph.CO},
       adsurl = {https://scixplorer.org/abs/2013ApJS..207...24G}
}

@ARTICLE{McCarthy1999,
       author = {{McCarthy}, Patrick J. and {Yan}, Lin and {Freudling}, Wolfram and {Teplitz}, Harry I. and {Malumuth}, Eliot M. and {Weymann}, Ray J. and {Malkan}, Matthew A. and {Fosbury}, Robert A.~E. and {Gardner}, Jonathan P. and {Storrie-Lombardi}, Lisa J. and et al.},
        title = "{Emission-Line Galaxies from the NICMOS/Hubble Space Telescope Grism Parallel   Survey}",
      journal = {\apj},
         year = 1999,
        month = aug,
       volume = {520},
       number = {2},
        pages = {548-563},
          doi = {10.1086/307491},
archivePrefix = {arXiv},
       eprint = {astro-ph/9902347},
 primaryClass = {astro-ph},
       adsurl = {https://scixplorer.org/abs/1999ApJ...520..548M}
}

@INPROCEEDINGS{Schlieder2024,
       author = {{Schlieder}, Joshua E. and {Barclay}, Thomas and {Barnes}, Amethyst and {Bray}, Evan and {Choi}, Ami and {Cromey}, Benjamin and {Delker}, Thomas and {Finch}, Timothy and {Frater}, Eric H. and {Hill}, Robert J. and et al.},
        title = "{Survey science with the Nancy Grace Roman Space Telescope Wide Field Instrument}",
    booktitle = {Space Telescopes and Instrumentation 2024: Optical, Infrared, and Millimeter Wave},
         year = 2024,
       editor = {{Coyle}, Laura E. and {Matsuura}, Shuji and {Perrin}, Marshall D.},
       series = {Society of Photo-Optical Instrumentation Engineers (SPIE) Conference Series},
       volume = {13092},
        month = aug,
          eid = {130920S},
        pages = {130920S},
          doi = {10.1117/12.3020622},
       adsurl = {https://scixplorer.org/abs/2024SPIE13092E..0SS}
}

@ARTICLE{Werner2007,
       author = {{Werner}, N. and {Churazov}, E. and {Finoguenov}, A. and {Markevitch}, M. and {Burenin}, R. and {Kaastra}, J.~S. and {B{\"o}hringer}, H.},
        title = "{Complex X-ray morphology of Abell 3128: a distant cluster behind a disturbed cluster}",
      journal = {\aap},
         year = 2007,
        month = nov,
       volume = {474},
       number = {3},
        pages = {707-716},
          doi = {10.1051/0004-6361:20077990},
archivePrefix = {arXiv},
       eprint = {0708.3253},
 primaryClass = {astro-ph},
       adsurl = {https://scixplorer.org/abs/2007A&A...474..707W}
}

@ARTICLE{Hincks2010,
       author = {{Hincks}, A.~D. and {Acquaviva}, V. and {Ade}, P.~A.~R. and {Aguirre}, P. and {Amiri}, M. and {Appel}, J.~W. and {Barrientos}, L.~F. and {Battistelli}, E.~S. and {Bond}, J.~R. and {Brown}, B. and et al.},
        title = "{The Atacama Cosmology Telescope (ACT): Beam Profiles and First SZ Cluster Maps}",
      journal = {\apjs},
         year = 2010,
        month = dec,
       volume = {191},
       number = {2},
        pages = {423-438},
          doi = {10.1088/0067-0049/191/2/423},
archivePrefix = {arXiv},
       eprint = {0907.0461},
 primaryClass = {astro-ph.CO},
       adsurl = {https://scixplorer.org/abs/2010ApJS..191..423H}
}

@ARTICLE{Chiang2013,
       author = {{Chiang}, Yi-Kuan and {Overzier}, Roderik and {Gebhardt}, Karl},
        title = "{Ancient Light from Young Cosmic Cities: Physical and Observational Signatures of Galaxy Proto-clusters}",
      journal = {\apj},
         year = 2013,
        month = dec,
       volume = {779},
       number = {2},
          eid = {127},
        pages = {127},
          doi = {10.1088/0004-637X/779/2/127},
archivePrefix = {arXiv},
       eprint = {1310.2938},
 primaryClass = {astro-ph.CO},
       adsurl = {https://scixplorer.org/abs/2013ApJ...779..127C}
}

@ARTICLE{Overzier2016,
       author = {{Overzier}, Roderik A.},
        title = "{The realm of the galaxy protoclusters. A review}",
      journal = {\aapr},
         year = 2016,
        month = nov,
       volume = {24},
       number = {1},
          eid = {14},
        pages = {14},
          doi = {10.1007/s00159-016-0100-3},
archivePrefix = {arXiv},
       eprint = {1610.05201},
 primaryClass = {astro-ph.GA},
       adsurl = {https://scixplorer.org/abs/2016A&ARv..24...14O}
}

@ARTICLE{Guo2025,
       author = {{Guo}, Zhiyuan and {Joshi}, Bhavin and {Walter}, C.~W. and {Troxel}, M.~A.},
        title = "{Simulating Continuum-based Redshift Measurement in the Roman's High Latitude Spectroscopic Survey}",
      journal = {\aj},
         year = 2025,
        month = jun,
       volume = {169},
       number = {6},
          eid = {320},
        pages = {320},
          doi = {10.3847/1538-3881/adcd6b},
archivePrefix = {arXiv},
       eprint = {2411.08035},
 primaryClass = {astro-ph.GA},
       adsurl = {https://scixplorer.org/abs/2025AJ....169..320G}
}

@ARTICLE{Muzzin2013,
       author = {{Muzzin}, Adam and {Marchesini}, Danilo and {Stefanon}, Mauro and {Franx}, Marijn and {McCracken}, Henry J. and {Milvang-Jensen}, Bo and {Dunlop}, James S. and {Fynbo}, J.~P.~U. and {Brammer}, Gabriel and {Labb{\'e}}, Ivo and et al.},
        title = "{The Evolution of the Stellar Mass Functions of Star-forming and Quiescent Galaxies to z = 4 from the COSMOS/UltraVISTA Survey}",
      journal = {\apj},
         year = 2013,
        month = nov,
       volume = {777},
       number = {1},
          eid = {18},
        pages = {18},
          doi = {10.1088/0004-637X/777/1/18},
archivePrefix = {arXiv},
       eprint = {1303.4409},
 primaryClass = {astro-ph.CO},
       adsurl = {https://scixplorer.org/abs/2013ApJ...777...18M}
}

@ARTICLE{Belli2019,
       author = {{Belli}, Sirio and {Newman}, Andrew B. and {Ellis}, Richard S.},
        title = "{MOSFIRE Spectroscopy of Quiescent Galaxies at 1.5 < z < 2.5. I. Evolution of Structural and Dynamical Properties}",
      journal = {\apj},
         year = 2017,
        month = jan,
       volume = {834},
       number = {1},
          eid = {18},
        pages = {18},
          doi = {10.3847/1538-4357/834/1/18},
archivePrefix = {arXiv},
       eprint = {1608.00608},
 primaryClass = {astro-ph.GA},
       adsurl = {https://scixplorer.org/abs/2017ApJ...834...18B}
}

@ARTICLE{Beverage2024,
       author = {{Beverage}, Aliza G. and {Kriek}, Mariska and {Suess}, Katherine A. and {Conroy}, Charlie and {Price}, Sedona H. and {Barro}, Guillermo and {Bezanson}, Rachel and {Franx}, Marijn and {Lorenz}, Brian and {Ma}, Yilun and et al.},
        title = "{The Heavy Metal Survey: The Evolution of Stellar Metallicities, Abundance Ratios, and Ages of Massive Quiescent Galaxies since z {\ensuremath{\sim}} 2}",
      journal = {\apj},
         year = 2024,
        month = may,
       volume = {966},
       number = {2},
          eid = {234},
        pages = {234},
          doi = {10.3847/1538-4357/ad372d},
archivePrefix = {arXiv},
       eprint = {2312.05307},
 primaryClass = {astro-ph.GA},
       adsurl = {https://scixplorer.org/abs/2024ApJ...966..234B}
}

@ARTICLE{ROTAC2025,
       author = {{Observations Time Allocation Committee}, Roman and {Community Survey Definition Committees}, Core},
        title = "{Roman Observations Time Allocation Committee: Final Report and Recommendations}",
      journal = {arXiv e-prints},
         year = 2025,
        month = may,
          eid = {arXiv:2505.10574},
        pages = {arXiv:2505.10574},
          doi = {10.48550/arXiv.2505.10574},
archivePrefix = {arXiv},
       eprint = {2505.10574},
 primaryClass = {astro-ph.IM},
       adsurl = {https://scixplorer.org/abs/2025arXiv250510574O}
}

@ARTICLE{Matthee2024,
       author = {{Matthee}, Jorryt and {Naidu}, Rohan P. and {Brammer}, Gabriel and {Chisholm}, John and {Eilers}, Anna-Christina and {Goulding}, Andy and {Greene}, Jenny and {Kashino}, Daichi and {Labbe}, Ivo and {Lilly}, Simon J. and et al.},
        title = "{Little Red Dots: An Abundant Population of Faint Active Galactic Nuclei at z {\ensuremath{\sim}} 5 Revealed by the EIGER and FRESCO JWST Surveys}",
      journal = {\apj},
         year = 2024,
        month = mar,
       volume = {963},
       number = {2},
          eid = {129},
        pages = {129},
          doi = {10.3847/1538-4357/ad2345},
archivePrefix = {arXiv},
       eprint = {2306.05448},
 primaryClass = {astro-ph.GA},
       adsurl = {https://scixplorer.org/abs/2024ApJ...963..129M}
}

@ARTICLE{Whitaker2013,
       author = {{Whitaker}, Katherine E. and {van Dokkum}, Pieter G. and {Brammer}, Gabriel and {Momcheva}, Ivelina G. and {Skelton}, Rosalind and {Franx}, Marijn and {Kriek}, Mariska and {Labb{\'e}}, Ivo and {Fumagalli}, Mattia and {Lundgren}, Britt F. and et al.},
        title = "{Quiescent Galaxies in the 3D-HST Survey: Spectroscopic Confirmation of a Large Number of Galaxies with Relatively Old Stellar Populations at z \raisebox{-0.5ex}\textasciitilde 2}",
      journal = {\apjl},
         year = 2013,
        month = jun,
       volume = {770},
       number = {2},
          eid = {L39},
        pages = {L39},
          doi = {10.1088/2041-8205/770/2/L39},
archivePrefix = {arXiv},
       eprint = {1305.1943},
 primaryClass = {astro-ph.CO},
       adsurl = {https://scixplorer.org/abs/2013ApJ...770L..39W}
}

@ARTICLE{Fumagalli2016,
       author = {{Fumagalli}, Mattia and {Franx}, Marijn and {van Dokkum}, Pieter and {Whitaker}, Katherine E. and {Skelton}, Rosalind E. and {Brammer}, Gabriel and {Nelson}, Erica and {Maseda}, Michael and {Momcheva}, Ivelina and {Kriek}, Mariska and et al.},
        title = "{Ages of Massive Galaxies at 0.5 > z > 2.0 from 3D-HST Rest-frame Optical Spectroscopy}",
      journal = {\apj},
         year = 2016,
        month = may,
       volume = {822},
       number = {1},
          eid = {1},
        pages = {1},
          doi = {10.3847/0004-637X/822/1/1},
archivePrefix = {arXiv},
       eprint = {1603.02689},
 primaryClass = {astro-ph.GA},
       adsurl = {https://scixplorer.org/abs/2016ApJ...822....1F}
}

@ARTICLE{DEugenio2021,
       author = {{D'Eugenio}, C. and {Daddi}, E. and {Gobat}, R. and {Strazzullo}, V. and {Lustig}, P. and {Delvecchio}, I. and {Jin}, S. and {Cimatti}, A. and {Onodera}, M.},
        title = "{HST grism spectroscopy of z {\ensuremath{\sim}} 3 massive quiescent galaxies. Approaching the metamorphosis}",
      journal = {\aap},
         year = 2021,
        month = sep,
       volume = {653},
          eid = {A32},
        pages = {A32},
          doi = {10.1051/0004-6361/202040067},
archivePrefix = {arXiv},
       eprint = {2012.02767},
 primaryClass = {astro-ph.GA},
       adsurl = {https://scixplorer.org/abs/2021A&A...653A..32D}
}

@ARTICLE{Fan2023,
       author = {{Fan}, Xiaohui and {Ba{\~n}ados}, Eduardo and {Simcoe}, Robert A.},
        title = "{Quasars and the Intergalactic Medium at Cosmic Dawn}",
      journal = {\araa},
         year = 2023,
        month = aug,
       volume = {61},
        pages = {373-426},
          doi = {10.1146/annurev-astro-052920-102455},
archivePrefix = {arXiv},
       eprint = {2212.06907},
 primaryClass = {astro-ph.GA},
       adsurl = {https://scixplorer.org/abs/2023ARA&A..61..373F}
}

@ARTICLE{Tee2023,
       author = {{Tee}, Wei Leong and {Fan}, Xiaohui and {Wang}, Feige and {Yang}, Jinyi and {Malhotra}, Sangeeta and {Rhoads}, James E.},
        title = "{Predicting the Yields of z > 6.5 Quasar Surveys in the Era of Roman and Rubin}",
      journal = {\apj},
         year = 2023,
        month = oct,
       volume = {956},
       number = {1},
          eid = {52},
        pages = {52},
          doi = {10.3847/1538-4357/acf12d},
archivePrefix = {arXiv},
       eprint = {2308.12278},
 primaryClass = {astro-ph.GA},
       adsurl = {https://scixplorer.org/abs/2023ApJ...956...52T}
}

@ARTICLE{Lopez-Navas2022,
       author = {{L{\'o}pez-Navas}, E. and {Mart{\'\i}nez-Aldama}, M.~L. and {Bernal}, S. and {S{\'a}nchez-S{\'a}ez}, P. and {Ar{\'e}valo}, P. and {Graham}, Matthew J. and {Hern{\'a}ndez-Garc{\'\i}a}, L. and {Lira}, P. and {Rojas Lobos}, P.~A.},
        title = "{Confirming new changing-look AGNs discovered through optical variability using a random forest-based light-curve classifier}",
      journal = {\mnras},
         year = 2022,
        month = jun,
       volume = {513},
       number = {1},
        pages = {L57-L62},
          doi = {10.1093/mnrasl/slac033},
archivePrefix = {arXiv},
       eprint = {2203.15040},
 primaryClass = {astro-ph.GA},
       adsurl = {https://scixplorer.org/abs/2022MNRAS.513L..57L}
}

@ARTICLE{Ricci2023,
       author = {{Ricci}, Claudio and {Trakhtenbrot}, Benny},
        title = "{Changing-look active galactic nuclei}",
      journal = {Nature Astronomy},
         year = 2023,
        month = nov,
       volume = {7},
        pages = {1282-1294},
          doi = {10.1038/s41550-023-02108-4},
archivePrefix = {arXiv},
       eprint = {2211.05132},
 primaryClass = {astro-ph.GA},
       adsurl = {https://scixplorer.org/abs/2023NatAs...7.1282R}
}

@ARTICLE{Finner2026,
       author = {{Finner}, Kyle},
        title = "{Weak Lensing with the Nancy Grace Roman Space Telescope: Disentangling Abell 3128 from the Background Clusters along the Line of Sight}",
      journal = {arXiv e-prints},
         year = 2026,
        month = dec,
          eid = {arXiv:2612.25358},
        pages = {arXiv:2612.25358},
          doi = {10.48550/arXiv.2612.25358},
archivePrefix = {arXiv},
       eprint = {2612.25358},
 primaryClass = {astro-ph.GA},
       adsurl = {https://scixplorer.org/abs/2026arXiv261225358F}
}

@article{Bertin1996,
	adsurl = {https://ui.adsabs.harvard.edu/abs/1996A&AS..117..393B},
	author = {{Bertin}, E. and {Arnouts}, S.},
	doi = {10.1051/aas:1996164},
	journal = {\aaps},
	month = jun,
	pages = {393-404},
	title = {{SExtractor: Software for source extraction.}},
	volume = {117},
	year = 1996}

@article{Madau2014,
	adsurl = {https://ui.adsabs.harvard.edu/abs/2014ARA&A..52..415M},
	archiveprefix = {arXiv},
	author = {{Madau}, Piero and {Dickinson}, Mark},
	doi = {10.1146/annurev-astro-081811-125615},
	eprint = {1403.0007},
	journal = {\araa},
	month = aug,
	pages = {415-486},
	primaryclass = {astro-ph.CO},
	title = {{Cosmic Star-Formation History}},
	volume = {52},
	year = 2014}

@article{Bruzual2003,
	adsurl = {https://ui.adsabs.harvard.edu/abs/2003MNRAS.344.1000B},
	archiveprefix = {arXiv},
	author = {{Bruzual}, G. and {Charlot}, S.},
	doi = {10.1046/j.1365-8711.2003.06897.x},
	eprint = {astro-ph/0309134},
	journal = {\mnras},
	month = oct,
	number = {4},
	pages = {1000-1028},
	primaryclass = {astro-ph},
	title = {{Stellar population synthesis at the resolution of 2003}},
	volume = {344},
	year = 2003}

@ARTICLE{Seo2003,
       author = {{Seo}, Hee-Jong and {Eisenstein}, Daniel J.},
        title = "{Probing Dark Energy with Baryonic Acoustic Oscillations from Future Large Galaxy Redshift Surveys}",
      journal = {\apj},
         year = 2003,
        month = dec,
       volume = {598},
       number = {2},
        pages = {720-740},
          doi = {10.1086/379122},
archivePrefix = {arXiv},
       eprint = {astro-ph/0307460},
 primaryClass = {astro-ph},
       adsurl = {https://scixplorer.org/abs/2003ApJ...598..720S}
}

@ARTICLE{Blake2003,
       author = {{Blake}, Chris and {Glazebrook}, Karl},
        title = "{Probing Dark Energy Using Baryonic Oscillations in the Galaxy Power Spectrum as a Cosmological Ruler}",
      journal = {\apj},
         year = 2003,
        month = sep,
       volume = {594},
       number = {2},
        pages = {665-673},
          doi = {10.1086/376983},
archivePrefix = {arXiv},
       eprint = {astro-ph/0301632},
 primaryClass = {astro-ph},
       adsurl = {https://scixplorer.org/abs/2003ApJ...594..665B}
}

@ARTICLE{Guzzo2008,
       author = {{Guzzo}, L. and {Pierleoni}, M. and {Meneux}, B. and {Branchini}, E. and {Le F{\`e}vre}, O. and {Marinoni}, C. and {Garilli}, B. and {Blaizot}, J. and {De Lucia}, G. and {Pollo}, A. and et al.},
        title = "{A test of the nature of cosmic acceleration using galaxy redshift distortions}",
      journal = {\nat},
         year = 2008,
        month = jan,
       volume = {451},
       number = {7178},
        pages = {541-544},
          doi = {10.1038/nature06555},
archivePrefix = {arXiv},
       eprint = {0802.1944},
 primaryClass = {astro-ph},
       adsurl = {https://scixplorer.org/abs/2008Natur.451..541G}
}

@ARTICLE{Wang2008,
       author = {{Wang}, Yun},
        title = "{Differentiating dark energy and modified gravity with galaxy redshift surveys}",
      journal = {\jcap},
         year = 2008,
        month = may,
       volume = {2008},
       number = {5},
          eid = {021},
        pages = {021},
          doi = {10.1088/1475-7516/2008/05/021},
archivePrefix = {arXiv},
       eprint = {0710.3885},
 primaryClass = {astro-ph},
       adsurl = {https://scixplorer.org/abs/2008JCAP...05..021W}
}

@ARTICLE{Kaiser1987,
       author = {{Kaiser}, Nick},
        title = "{Clustering in real space and in redshift space}",
      journal = {\mnras},
         year = 1987,
        month = jul,
       volume = {227},
        pages = {1-21},
          doi = {10.1093/mnras/227.1.1},
       adsurl = {https://scixplorer.org/abs/1987MNRAS.227....1K}
}
\bibliographystyle{aasjournal}

\end{document}